\documentclass[aps,prl,reprint,superscriptaddress,longbibliography,floatfix]{revtex4-1}
\usepackage[T1]{fontenc}
\usepackage{lmodern}
\usepackage[utf8]{inputenc}
\usepackage{amsmath,amssymb,amsfonts,amsthm,bm,graphicx,booktabs,xcolor}
\usepackage[colorlinks=true,citecolor=blue,linkcolor=blue,urlcolor=blue]{hyperref}
\allowdisplaybreaks
\newcommand{\dd}{\mathrm d}

\hypersetup{pdftitle={Event-Triggered Optical Tuning With A Matched Interferometer Control Sensor},pdfauthor={Kashif Ammar Yasir}}
\begin{document}
\title{Event-Triggered Optical Tuning With A Matched Interferometer Control Sensor}
\author{Kashif Ammar Yasir}
\email{kayasir@zjnu.edu.cn}
\affiliation{Department of Physics, Zhejiang Normal University, Jinhua 321004, China.}
\date{December 3, 2026}

\begin{abstract}
Optical tuning changes both a gravitational-wave signal and the sensor used to control the detector. We derive a causal two-state filter that recovers the reference deterministic sensor response in a tuned cavity model. Combining this filter with early source selection gives $59$--$79\%$ more expected frequency information than optimized static schedules at equal detection yield in a historical LIGO model. Timing errors, optical loss, failed switches and recovery time enter the comparison. The result identifies measurable conditions for a net benefit from event-triggered tuning.
\end{abstract}
\maketitle

Gravitational-wave detectors use one optical response to discover sources and measure their properties. A narrow kilohertz resonance can improve neutron-star remnant measurements, but usually reduces sensitivity elsewhere \cite{ganapathy}. Early inspiral detection could allow the instrument to change its response before merger. This opportunity raises a coupled problem: the switch changes the feedback sensor as well as the gravitational-wave response, and its scientific value depends on which sources can be selected in time.

Variable-reflectivity signal recycling has been demonstrated in the laboratory \cite{devine}, and dynamically tuned interferometers have been studied in the time domain \cite{simakov}. Quantum input and output filtering provides the broader framework \cite{caves,kimble,buchen,danilishin}; frequency-dependent squeezing now improves operating detectors \cite{fds,performance}. We derive a causal filter that preserves the reference deterministic sensor response and evaluate an observing policy that selects sources before tuning. Arm power remains fixed. The static comparator can optimize its readout quadrature separately at every frequency and mix fixed settings independently of source arrivals. The proposed benefit comes from choosing when to use a response, after receiving source information, as well as from changing that response.

Source selection matters because event counts and information have different distance dependence. For standardized sources distributed uniformly in Euclidean volume, the nearest fraction $q$ of events carries a fraction $q^{1/3}$ of the total frequency information. Early triggers may therefore select relatively few events yet retain much of the information. We calculate whether this selection offsets the bandwidth and operating costs at equal detection yield.

\begin{figure*}[t]
\centering\includegraphics[width=\textwidth]{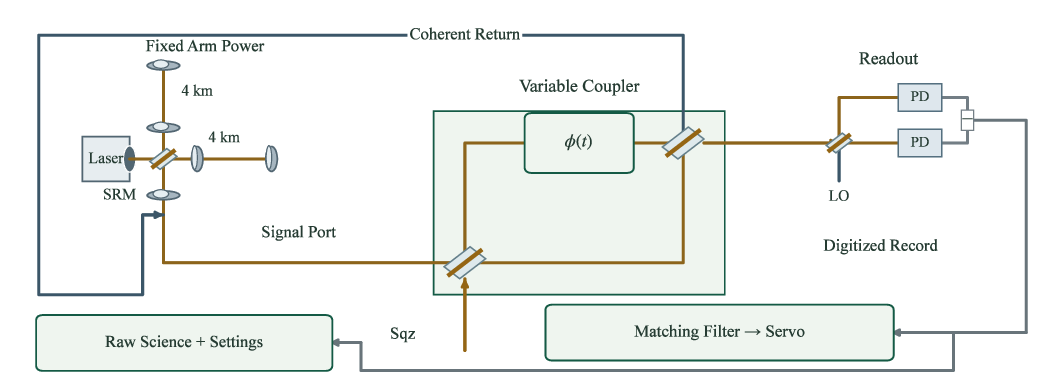}
\caption{Optical and digital connections. A two-path coupler returns part of the signal-port field while the other output reaches balanced readout. Sqz and LO denote the squeezed input and independent local oscillator. One digitized record supplies the science likelihood and the causal matching filter. The main arms remain fixed; isolation, phase control and carrier rejection enter the added loss budget.}
\label{fig:scheme}
\end{figure*}

\emph{Preserving the control sensor.}---Let an optical state obey $\dot z=A_rz+Bu$, with measured output $y=c_rCz$. The setting $r(t)$ is known, $B$ and $C$ are fixed, and the calibrated gain $c_r$ is nonzero. An additive filter
\begin{equation}\label{eq:filter}
 \dot e=A_0e+L_r y/c_r,\qquad z_v=z+e
\end{equation}
recovers $\dot z_v=A_0z_v+Bu$ for every input and state precisely when
\begin{equation}\label{eq:factor}
 A_0-A_r=L_rC.
\end{equation}
Adding the state equations proves sufficiency and necessity within this construction. Equivalently, $\ker C\subseteq\ker(A_0-A_r)$: the drift change must act through a measured coordinate. This gives a direct experimental rejection test. If unobserved states change the switched drift, an extra witness or another optical family is needed. General model matching is established \cite{perdon}; the contribution here is the optical realization and its connection to an observing policy.

For the phase-signal subspace of tuned coupled cavities, choose $z=(p_a,x_b)^T$, $B=(1,0)^T$, $C=(0,1)$ and
\begin{equation}\label{eq:optical}
 A_r=\begin{pmatrix}-\gamma_a&-g\\g&-\gamma_r\end{pmatrix},\quad
 \gamma_r=\gamma_b\frac{1-r\ell}{1+r\ell},\quad \ell=\sqrt{1-\epsilon}.
\end{equation}
The return amplitude is $r$, added power loss is $\epsilon$, and $\gamma_b$ is the reference extraction rate. The output gain is $c_r=\ell\sqrt{2\gamma_b}\sqrt{1-r^2}/(1+r\ell)$. Taking $L_r=(0,\gamma_r-\gamma_b)^T$ gives the controller record $y_v=c_0(y/c_r+e_2)$. The filter uses two states, retains memory through the ramp, and requires no derivative of either the setting or the photocurrent. Matched initial conditions and calibrated gains are required; errors create residual forcing. The construction recovers the sensor transfer seen by the reference controller. It does not assert that every noise path or observatory loop is unchanged.

Positive linewidths give $\partial_t\|z\|^2=-2\gamma_a p_a^2-2\gamma_r x_b^2$ for zero drive. In the exactly matched tuned mechanical model, the reference feedback dynamics and stable optical difference dynamics form a cascade. Detuning generally introduces an unmeasured quadrature; the supplement derives the additional sensing requirement and its vacuum cost. Full carrier, alignment and auxiliary loops require a separate multivariable analysis.

The raw photocurrent remains the science record (Fig.~\ref{fig:scheme}). Its electrical copy can feed the controller without dividing the optical field. Known feedback processing does not create information \cite{harris}; optical tuning changes the response before detection. Matching the deterministic sensor does not match its noise. New vacuum fields and detector noise propagate through the filter, and the raw and filtered records remain correlated. Their joint likelihood cannot count them as independent observations. Balanced readout provides an independent local oscillator \cite{fritschel}.

\begin{figure*}[t]
\centering\includegraphics[width=\textwidth]{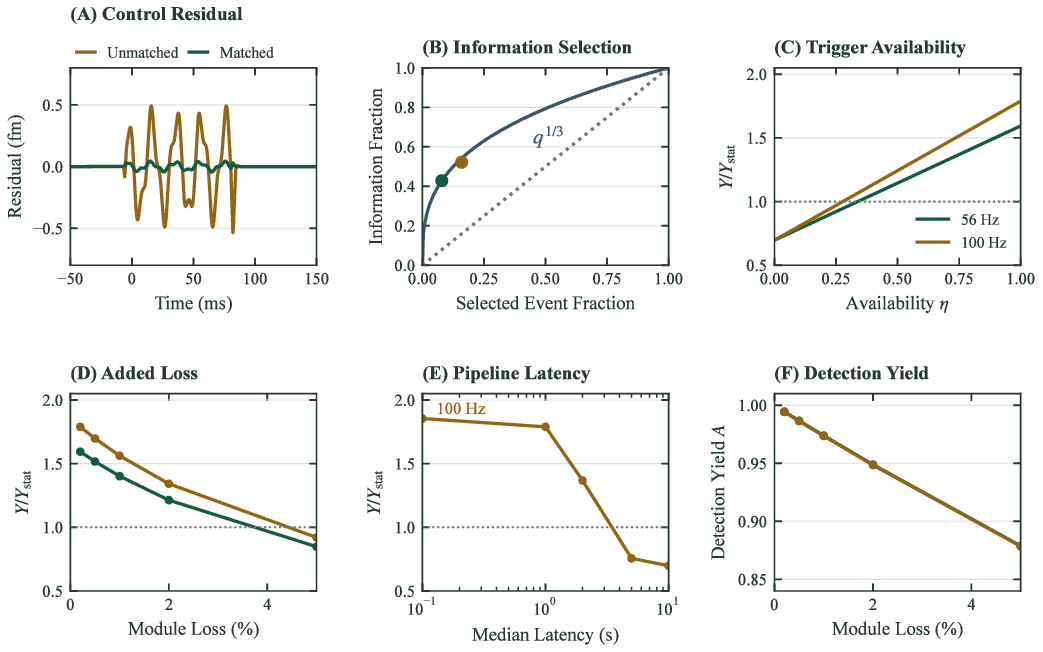}
\caption{Control and net observing results. (A) Switched displacement residual at 16,384 Hz. (B) Event fraction and information fraction selected by early triggers. (C--E) Information yield relative to the optimized static schedule at equal detection yield, varying availability, module loss and median latency. (F) Net detection yield. Green and ochre denote 56- and 100-Hz cutoffs; the other assumptions are stated in the text. Dotted unity lines mark equal information. These are predictions for the declared standardized population and pipeline model.}
\label{fig:results}
\end{figure*}

\emph{Physical model and control test.}---We use the historical Livingston parameters of Ref.~\cite{parameters}: 3995-m arms, a 55-m signal-recycling cavity, 257.2-kW arm power, 1064-nm light and 40-kg mirrors. Mirror power transmissions are 0.0148 at the arm input and 0.325 at the signal-recycling mirror. These give $g=3.89029\times10^4\,\mathrm{s}^{-1}$, $\gamma_b=5.33879\times10^5\,\mathrm{s}^{-1}$ and $\gamma_a=1.50084\,\mathrm{s}^{-1}$. We assign $\epsilon=0.002$ and a model 100-Hz controller with $63.33^\circ$ nominal phase margin.

For a 2-ms ramp to $r=0.79247$, held-command mechanical propagation at 16,384 Hz reduces the relative displacement-trajectory error from $6.95\%$ to $0.605\%$ (Fig.~\ref{fig:results}A). At 65,536 Hz the matched residual is $0.126\%$. The continuous identity therefore has a measurable digital implementation cost. Independent displacement injections can test this sampling dependence.

Endpoint spectra include radiation pressure, source filtering, squeeze-angle noise, independent loss vacua, 92\% detection efficiency and a shared classical strain-noise budget. Readout and squeeze settings are fixed during each triggered event. The shared classical budget is modeled; additional technical-noise ports are not resolved. For a damped 3-kHz signal with 10-ms decay and 0.5-ms rise, the active endpoint gives a local shape-precision factor 1.995 against the ordinary optimized squeezed reference after removing amplitude and phase nuisances.

\emph{A population observable.}---Let $\kappa$ be a common fractional shift of the remnant frequency in a standardized waveform family. Each event has an unknown amplitude, phase and decay time. Eliminating those three nuisances gives efficient frequency information, which adds across independent events. At equal amplitude, its ratios to the reference are $j_i=0.99060$ in the idle state and $j_a=3.98417$ in the active state. The objective is this shared frequency shift; mapping it to an equation-of-state parameter requires a source model.

Write $x=D_{\rm eff}/D_0$, where the reference inspiral SNR is $8/x$, and adopt the Euclidean density $3x^2\,\dd x$. Remnant amplitude is proportional to inspiral amplitude, with orientation absorbed into effective distance. A static setting with relative inspiral reach $d$ detects $N_0d^3$ events per search time and collects normalized information $jd$, since each event contributes information proportional to $x^{-2}$. Thus a sharp selection at $x=a<d$ contains fractions $(a/d)^3$ and $a/d$ of events and information, respectively (Fig.~\ref{fig:results}B).

For early SNR threshold $\rho_E$ and inspiral cutoff $f_c$, the selection horizon is
\begin{equation}\label{eq:early}
 a=\frac{8}{\rho_E}\left[\frac{\int_{20}^{f_c} f^{-7/3}/S_i(f)\,\dd f}{I_0}\right]^{1/2},
\end{equation}
where $S_i$ is the idle strain spectrum and $I_0$ is the reference full-inspiral integral. Early-warning searches use truncated templates \cite{magee,warning}, but actual selection depends on network and pipeline performance \cite{magee2022}. We specify those assumptions rather than assign an arbitrary eligible fraction.

A second-post-Newtonian inspiral Fisher calculation, marginalizing phase, masses and a free spin-orbit coefficient \cite{cutler,poisson}, gives timing uncertainty $\sigma_t(x)=s_tx$. A Gaussian $\pm3\sigma_t$ window has coverage $P_w=0.99730$. A 2-ms ramp precedes that window; the active interval is $T(x)=6\sigma_t(x)+0.122$ s. We assume independent lognormal pipeline latency with median 1 s and log standard deviation 0.5. Its probability of meeting the deadline, multiplied by additional availability $\eta$, defines $p(x)$ for $x<a$.

The selected event's inspiral is charged for the earliest switch in its timing window, using the idle spectrum below the corresponding frequency and the active spectrum above it. All early-selected sources in the quoted cases remain above the final inspiral threshold under this conservative split spectrum. Failed or uncovered switches receive zero science credit, as do other events arriving during active or recovery intervals. Set $s=(1-p_f)P_w$, with switch-failure probability $p_f$. The normalized detection and information yields are
\begin{align}\label{eq:yields}
 A&=L\left[d_i^3-(1-s)\int_0^a3x^2p(x)\,\dd x\right],\\
 Y&=L\left[j_id_i+(sj_a-j_i)\int_0^ap(x)\,\dd x\right].
\end{align}
An explicit detection indicator replaces the active terms if selected sources fail the final threshold.

Only triggers arriving during search time are accepted. In this renewal model the live fraction obeys
\begin{equation}\label{eq:live}
 L^{-1}=1+N_0\!\int_0^a3x^2p(x)T(x)\,\dd x+R_FT(a)+R_Tp_fT_R,
\end{equation}
where $R_T=N_0\int_0^a3x^2p(x)\,\dd x+R_F$, $R_F$ is the false-trigger rate and $T_R$ the recovery time. Rates and times use common units. We assign $N_0=100$ per year, $R_F=1$ per day, $p_f=10^{-3}$ and $T_R=600$ s. These values set operating costs, not a predicted LIGO event rate. At 56 Hz, active and recovery intervals occupy about 487 and 224 s per search year. Independent quadrature and a two-million-cycle renewal calculation check the yields.

\emph{Net benefit against static operation.}---The comparator can alternate fixed optical settings independently of source arrivals. For signed return amplitudes from $-0.5$ to 0.9, it optimizes source angle and squeezing strength for weighted detection and information yields. An independently optimal real readout quadrature at each frequency gives it a favorable relaxation with no extra filter-loss charge. The upper envelope of mixtures of these settings defines $Y_{\rm stat}(A)$. The optimization is restricted to this sampled optical family.

At $\rho_E=12$ and $f_c=56$ Hz, $a\simeq0.428$. Accepted early triggers contain $7.86\%$ of idle detections but $42.8\%$ of their information. Equations~\eqref{eq:yields}--\eqref{eq:live} give $A=0.9944$ and $Y=2.263$; the static envelope gives $Y_{\rm stat}=1.420$, hence $Y/Y_{\rm stat}=1.594$. At 100 Hz, the corresponding selected fractions are $15.9\%$ and $52.2\%$, with $A=0.9941$ and $Y/Y_{\rm stat}=1.789$. Square-root precision proxies are 1.262 and 1.338. These are ratios of expected information. A finite campaign can be dominated by its nearest events: the ideal Euclidean model has finite mean information but an unbounded second moment if distance extends to zero. A specified nearby-source cutoff or a discrete galaxy population is needed for campaign-variance forecasts, as derived in the Supplemental Material. The quoted square roots therefore describe accumulated-information proxies, not an average precision gain over observing campaigns.

The advantage has finite operating margins (Fig.~\ref{fig:results}C--F). At nominal loss, additional availability must exceed about one third for 56-Hz triggers and somewhat less for 100-Hz triggers. At 2\% module loss, the information ratios remain about 1.21 and 1.34; at 5\% they fall below unity. The 100-Hz option has only about 2.25 s before merger and is especially sensitive to latency. A measured latency distribution should therefore determine the cutoff. The gain comes chiefly from selecting informative sources, rather than from the small time-duty penalty.

A realistic population will change these weights through masses, remnant survival, relative amplitudes and waveform uncertainty. Shared model errors introduce common nuisances and can limit accumulated information. The endpoint calculation also requires the transient covariance to settle before the remnant window. Deterministic control matching alone does not establish that condition.

A prototype can measure the setting-dependent optical drift and gain, test sampled matching with independent displacement injections, and process synthetic chirps and remnants through the trigger and actuator chain. Carrier handling may set the main hardware constraint. In the supplement's 50-mW reference-output example, preserving the chosen carrier state requires 84.4 mW of auxiliary coherent injection, or 42.2 W before a 0.2\% tap. An independent-local-oscillator prototype must measure its loss, phase noise and carrier leakage before integration with the detector controls \cite{macmillan}.

Causal sensor matching provides a way to test optical tuning without changing the reference deterministic control response. For the stated plant and pipeline model, selecting sources before tuning increases expected frequency information at nearly unchanged detection yield relative to the reoptimized static schedule. The decisive prototype measurements are the drift factorization, sampled residual, end-to-end latency and added optical noise. These provide direct tests of the conditions behind the observing benefit. The Supplemental Material provides the detailed optical, mechanical, noise, timing and population calculations \cite{supplement}. The code and data supporting this study will be provided by the corresponding author upon reasonable request.

\begin{acknowledgments}
	K.A.Y. acknowledges support from the Research Fund for International Young
	Scientists of the NSFC under Grant No.~KYZ04Y22050, Zhejiang Normal University
	research funding under Grant No.~ZC304021914, and the Zhejiang Province
	postdoctoral research project under Grant No.~ZC304021952.
\end{acknowledgments}
\textit{Data availability.---} The data and code supporting the findings of this study are available from the corresponding author upon reasonable request.


\begin{thebibliography}{99}
\bibitem{ganapathy} D. Ganapathy, L. McCuller, J. G. Rollins, E. D. Hall, L. Barsotti and M. Evans, Tuning Advanced LIGO to kilohertz signals from neutron-star collisions, \href{https://doi.org/10.1103/PhysRevD.103.022002}{Phys. Rev. D \textbf{103}, 022002 (2021)}.
\bibitem{devine} G. de Vine, D. A. Shaddock and D. E. McClelland, Experimental demonstration of variable-reflectivity signal recycling for interferometric gravitational-wave detectors, \href{https://doi.org/10.1364/OL.27.001507}{Opt. Lett. \textbf{27}, 1507 (2002)}.
\bibitem{simakov} D. A. Simakov, Time-domain analysis of a dynamically tuned signal recycled interferometer for the detection of chirp gravitational waves from coalescing compact binaries, \href{https://doi.org/10.1103/PhysRevD.90.102003}{Phys. Rev. D \textbf{90}, 102003 (2014)}.
\bibitem{caves} C. M. Caves, Quantum-mechanical noise in an interferometer, \href{https://doi.org/10.1103/PhysRevD.23.1693}{Phys. Rev. D \textbf{23}, 1693 (1981)}.
\bibitem{kimble} H. J. Kimble, Y. Levin, A. B. Matsko, K. S. Thorne, and S. P. Vyatchanin, Conversion of conventional gravitational-wave interferometers into quantum nondemolition interferometers by modifying their input and/or output optics, \href{https://doi.org/10.1103/PhysRevD.65.022002}{Phys. Rev. D \textbf{65}, 022002 (2001)}.
\bibitem{buchen} A. Buonanno and Y. Chen, Improving the sensitivity to gravitational-wave sources by modifying the input-output optics of advanced interferometers, \href{https://doi.org/10.1103/PhysRevD.69.102004}{Phys. Rev. D \textbf{69}, 102004 (2004)}.
\bibitem{danilishin} S. L. Danilishin and F. Ya. Khalili, Quantum Measurement Theory in Gravitational-Wave Detectors, \href{https://doi.org/10.12942/lrr-2012-5}{Living Rev. Relativity \textbf{15}, 5 (2012)}.
\bibitem{fds} D. Ganapathy \emph{et al.}, Broadband Quantum Enhancement of the LIGO Detectors with Frequency-Dependent Squeezing, \href{https://doi.org/10.1103/PhysRevX.13.041021}{Phys. Rev. X \textbf{13}, 041021 (2023)}.
\bibitem{performance} E. Capote \emph{et al.}, Advanced LIGO detector performance in the fourth observing run, \href{https://doi.org/10.1103/PhysRevD.111.062002}{Phys. Rev. D \textbf{111}, 062002 (2025)}.
\bibitem{perdon} A. M. Perdon, G. Conte and E. Zattoni, Necessary and sufficient conditions for asymptotic model matching of switching linear systems, \href{https://doi.org/10.1016/j.automatica.2015.11.017}{Automatica \textbf{64}, 294 (2016)}.
\bibitem{harris} G. I. Harris, D. L. McAuslan, T. M. Stace, A. C. Doherty and W. P. Bowen, Minimum requirements for feedback enhanced force sensing, \href{https://doi.org/10.1103/PhysRevLett.111.103603}{Phys. Rev. Lett. \textbf{111}, 103603 (2013)}.
\bibitem{fritschel} P. Fritschel, M. Evans and V. Frolov, Balanced homodyne readout for quantum limited gravitational wave detectors, \href{https://doi.org/10.1364/OE.22.004224}{Opt. Express \textbf{22}, 4224 (2014)}.
\bibitem{parameters} W. Jia, \href{https://dcc-llo.ligo.org/LIGO-T2300439/public}{LIGO-T2300439-v1}, historical Livingston commissioning parameters (14 January 2024), \texttt{L1\_0514\_FC7000.yaml}.
\bibitem{magee} R. Magee \emph{et al.}, First demonstration of early warning gravitational-wave alerts, Astrophys. J. Lett. \textbf{910}, L21 (2021), \href{https://doi.org/10.3847/2041-8213/abed54}{DOI}.
\bibitem{warning} IGWN, \href{https://rtd.igwn.org/projects/userguide/en/latest/early_warning.html}{Early-Warning Alerts, user guide} (accessed 25 November 2026).
\bibitem{magee2022} R. Magee and S. Borhanian, Realistic observing scenarios for the next decade of early warning detection of binary neutron stars, \href{https://doi.org/10.3847/1538-4357/ac7f33}{Astrophys. J. \textbf{935}, 139 (2022)}.
\bibitem{cutler} C. Cutler and \'E. E. Flanagan, Gravitational waves from merging compact binaries: How accurately can one extract the binary's parameters from the inspiral waveform?, \href{https://doi.org/10.1103/PhysRevD.49.2658}{Phys. Rev. D \textbf{49}, 2658 (1994)}.
\bibitem{poisson} E. Poisson and C. M. Will, Gravitational waves from inspiralling compact binaries: Parameter estimation using second-post-Newtonian waveforms, \href{https://doi.org/10.1103/PhysRevD.52.848}{Phys. Rev. D \textbf{52}, 848 (1995)}.
\bibitem{macmillan} I. A. O. MacMillan and L. P. McCuller, Robust bilinear-noise-optimal control for gravitational-wave detectors: A mixed LQG and $\mathcal H_\infty$ approach, \href{https://doi.org/10.1103/wm9p-zmxc}{Phys. Rev. D \textbf{113}, 082001 (2026)}.
\bibitem{supplement} See Supplemental Material at [URL will be inserted by publisher] for the optical and mechanical equations, sampled implementation, carrier budget, noise and waveform models, static optimization, population integrals and numerical checks.
\end{thebibliography}
\end{document}


\title{\texorpdfstring{Supplementary Information:\\Event-Triggered Optical Tuning With A Matched Interferometer Control Sensor}{Supplementary Information: Event-Triggered Optical Tuning With A Matched Interferometer Control Sensor}}
\author{Kashif Ammar Yasir}
\email{kayasir@zjnu.edu.cn}
\affiliation{Department of Physics, Zhejiang Normal University, Jinhua 321004, China.}
\date{December 3, 2026}

\maketitle
This supplement derives the additive matching condition, tuned optical realization, mechanical normalization, carrier displacement and information accounting. It also specifies the stationary noise model, waveform derivatives, static comparator, timing calculation and observing policy. The calculations use the model parameters below; full-detector control and noise measurements are outside their scope.

\section{Physical boundary, parameters and normalization}\label{sec:parameters}
The proposed module changes the optical boundary condition at the signal port. The circulating arm power and principal arm dimensions are fixed. A classical setting command controls an amplitude reflectivity $r$ with $|r|<1$; a separate power loss $\epsilon$ represents the added module. The amplitude transmission is $t_r=\sqrt{1-r^2}$ and the surviving amplitude is $\ell=\sqrt{1-\epsilon}$. Negative $r$ denotes the opposite coherent-coupling sign within the same algebraic family, not a negative power reflectivity.

The historical public Livingston parameter file is \texttt{L1\_0514\_FC7000.yaml}, from LIGO-T2300439-v1 \cite{parameters}. The numerical model uses the values below. The file is preserved unchanged even where a model override is applied. The distinction between a source value, a model choice and an operational assumption is necessary for reproduction.
\begin{table}[ht]\centering\small
\caption{Optical quantities and modeling choices.}
\begin{tabular}{p{.42\textwidth}p{.21\textwidth}p{.27\textwidth}}\toprule
Quantity&Value&Role\\\midrule
Arm length $L$&3995 m&Historical source\\
Signal-recycling length $l_s$&55 m&Historical source\\
Circulating arm power&257.2 kW&Historical source\\
Laser wavelength&1064 nm&Historical source\\
ITM power transmission&0.0148&Historical source\\
SRM power transmission&0.325&Historical source\\
Loss per arm mirror&37.5 ppm&Historical source\\
ETM power transmission&5 ppm&Historical source\\
Photodetection efficiency&0.92&Historical source\\
Injection loss&0.071&Historical source\\
Squeezing-angle RMS&0.027 rad&Historical source\\
Generated squeezing cap&17.4 dB&Search constraint\\
SRC tune phase&0&Model override\\
Input filter cavity&Source settings&Held fixed\\
Added module loss&0.2--5\%&Assumed scan\\
Active coupling $r_a$&0.7924716604&Selected endpoint\\\bottomrule
\end{tabular}
\end{table}

The reduced coupled-cavity rates are
\begin{align}
 g&=\frac{c\sqrt{T_{\rm ITM}}}{2\sqrt{Ll_s}},\\
 \gamma_b&=\frac{c}{l_s}\frac{1-\sqrt{1-T_{\rm SRM}}}{1+\sqrt{1-T_{\rm SRM}}},\\
 \gamma_a&=\frac{c(2\times37.5+5)10^{-6}}{4L}.
\end{align}
They evaluate to $38902.8867$, $533879.256$ and $1.50083834\ \mathrm{s^{-1}}$. These are rates in angular-frequency equations; dividing by $2\pi$ gives a corresponding frequency in hertz. The reduced drift is an optical approximation used for the matching proof. The endpoint GWINC calculation retains propagation effects and is not obtained by extending this two-state approximation to arbitrary frequency.

The parameter file describes more of the instrument than the scalar, single-spatial-mode calculation uses. Spatial mismatch and individual technical-noise paths are not propagated. The generic classical strain floor and tuned SRC are modeling choices, so the calculation represents a historical-parameter model rather than the current observatory configuration.

\section{Additive matching theorem and residual forcing}\label{sec:matching}
Consider a family of deterministic state equations
\begin{equation}
 \dot z=A_rz+Bu,\qquad\bar y=Cz,
\end{equation}
with a common state space, input matrix and measured coordinate. Suppose a filter has state $e$ of the same dimension and dynamics $\dot e=A_0e+L_r\bar y$. Defining $z_v=z+e$ gives
\begin{equation}\label{eq:virtualgeneral}
 \dot z_v=A_0z_v+Bu+R_rz,\qquad R_r=A_r-A_0+L_rC.
\end{equation}
Thus $R_r=0$ is sufficient for exact reference dynamics for arbitrary input and setting history. If exact equality is required for every possible state $z$, $R_rz=0$ for all $z$ implies $R_r=0$, proving necessity within this architecture.

The factorization $D_r=A_0-A_r=L_rC$ exists if and only if $\ker C\subseteq\ker D_r$. Necessity is immediate. For sufficiency, define a linear map on the range of $C$ by $L_r(Cz)=D_rz$. If $Cz=Cz'$, then $z-z'\in\ker C$ and the kernel inclusion gives $D_rz=D_rz'$, so the definition is well posed. Extend this map arbitrarily outside the range of $C$. For a single nonzero measured row, the factorization directly identifies the required column $L_r$.

Let $z_0$ solve the reference equation with the same $u$. Under exact factorization, $\delta=z_v-z_0$ satisfies $\dot\delta=A_0\delta$. Matching $z_v(t_0)=z_0(t_0)$ gives equality at every later time. Otherwise the initial discrepancy decays if $A_0$ is Hurwitz. Initial filter state is therefore part of the implementation, especially if a nonzero optical mean or stored cavity field is present at the first switch.

With a residual $R_r$, the error has the variation-of-constants form
\begin{equation}\label{eq:residualbound}
 \delta(t)=e^{A_0(t-t_0)}\delta(t_0)
 +\int_{t_0}^{t}e^{A_0(t-s)}R_{r(s)}z(s)\dd s.
\end{equation}
If $\|e^{A_0t}\|\le Me^{-\alpha t}$, then
\begin{equation}
 \|\delta(t)\|\le Me^{-\alpha(t-t_0)}\|\delta(t_0)\|
 +\frac{M}{\alpha}\sup_{s\in[t_0,t]}\|R_{r(s)}z(s)\|.
\end{equation}
This bound makes the source of imperfect matching explicit. It is not a numerical robust-stability certificate because the actual state magnitude and residual depend on the closed loop.

A changed input matrix adds $(B_r-B_0)u$ to the residual, while an unknown output gain changes the filter's estimate of $Cz$. Noise added in the processed branch is a further input. Each requires an enlarged model. The kernel condition applies to the stated additive construction; other observers may remain possible when it fails. General switching-system matching is discussed in Ref.~\cite{perdon}.

\section{Tuned optical realization and stability}\label{sec:optical}
Choose $z=(p_a,x_b)^{\mathsf T}$ for the tuned signal subspace. The drift is
\begin{equation}
 A_r=\begin{pmatrix}-\gamma_a&-g\\g&-\gamma_r\end{pmatrix},\quad
 C=\begin{pmatrix}0&1\end{pmatrix}.
\end{equation}
The coherent return path modifies only the second damping coefficient:
\begin{equation}
 \gamma_r=\gamma_b\frac{1-r\ell}{1+r\ell},\qquad
 c_r=\ell\sqrt{2\gamma_b}\frac{\sqrt{1-r^2}}{1+r\ell}.
\end{equation}
For the stated range $|r|<1$ and $0<\ell\le1$, the denominator is positive and $\gamma_r>0$. The output gain is nonzero away from $|r|=1$. Approaching a perfectly reflecting endpoint would make division by $c_r$ ill conditioned and is excluded from the implementation range.

The factorization column is $L_r=(0,\gamma_r-\gamma_b)^{\mathsf T}$. At fixed setting, Laplace transformation of the filter gives
\begin{equation}
 e_2(s)=\frac{(\gamma_r-\gamma_b)(s+\gamma_a)}{D_0(s)}\bar y(s),
 \quad D_0(s)=(s+\gamma_a)(s+\gamma_b)+g^2.
\end{equation}
Therefore
\begin{equation}
 \bar y+e_2=\frac{D_r(s)}{D_0(s)}\bar y,
 \quad D_r(s)=(s+\gamma_a)(s+\gamma_r)+g^2.
\end{equation}
This derives the proper transfer ratio in the main article. The state realization remains valid when $r(t)$ changes because the time dependence enters $L_r$ directly. No stationary approximation is used in the deterministic identity.

For the isolated tuned optical pair, the Euclidean energy derivative is
\begin{equation}
 \frac{\dd}{\dd t}(p_a^2+x_b^2)=-2\gamma_ap_a^2-2\gamma_rx_b^2.
\end{equation}
A setting range bounded away from zero damping gives a common quadratic Lyapunov function. This establishes stability under arbitrary setting rates for the homogeneous optical pair. In the tuned mechanical example, the amplitude pair is likewise a stable autonomous subsystem. It drives the reference mechanical and virtual-sensor loop through radiation pressure, while the remaining phase difference follows a stable optical system driven by that reference trajectory. The resulting cascade is stable when the reference loop is stable.

The result relies on the triangular structure of the tuned model. Detuning couples amplitude and phase, introducing an unmeasured component into the drift difference. The two-state factorization then generally fails. Stability of the frozen detuned system is insufficient to establish stability during arbitrary switching or robustness to angular modes, electronics delay and saturation.

The numerical setting ramp is a half cosine. For a ramp ending at $t_f$ with width $w$,
\begin{equation}
 r(t)=\frac{r_a}{2}[1-\cos(\pi x)],\qquad
 x=\operatorname{clip}\!\left(\frac{t-t_f+w}{w},0,1\right).
\end{equation}
The control example uses $w=2$ ms, an initial ramp ending at $-5$ ms and a return from 80 to 82 ms. This schedule is a deterministic test trajectory, distinct from the wider timing windows used in the observing policy.

\begin{figure}[tb]\centering\includegraphics[width=.94\textwidth,height=.69\textheight,keepaspectratio]{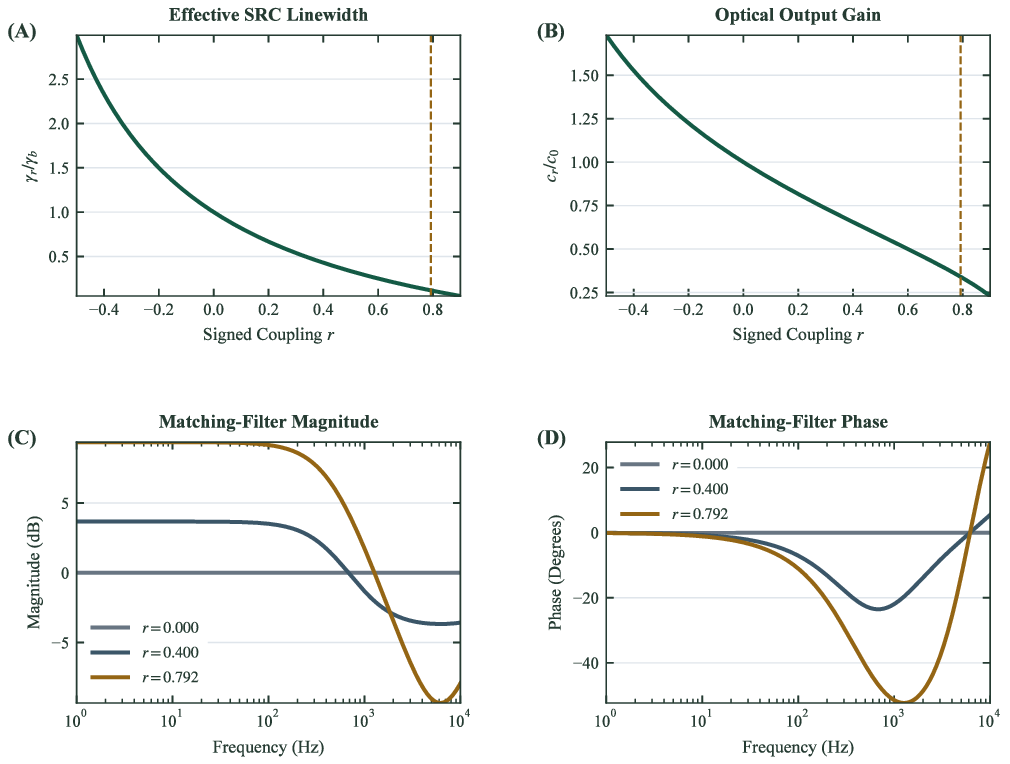}\caption{\textbf{Tuned optical family and matching filter.} Linewidth and output gain versus signed optical coupling, together with the fixed-setting matching-filter magnitude and phase. The active endpoint is marked. Filter gains describe the transformed control signal and do not represent an independent improvement in measurement information.}\label{fig:s1}\end{figure}

\section{Mechanical servo and radiation pressure}\label{sec:mechanical}
For one arm with photon number $N=2LP_{\rm arm}/(\hbar\omega_0c)$, define $k_x=(\omega_0/L)\sqrt N$. Optical quadratures are normalized by this displacement-coupling scale. The differential coordinate is $x=\delta L_x-\delta L_y$. With four equal test masses of mass $m$, the collective coordinate has effective mass $m_{\rm eff}=m/4$. The normalized radiation-pressure coupling is
\begin{equation}
 \frac{\hbar k_x^2}{m_{\rm eff}}=\frac{8\omega_0P_{\rm arm}}{mcL}=2J,
 \qquad J=\frac{4\omega_0P_{\rm arm}}{mcL}.
\end{equation}
For $m=40$ kg, $J=3.8018276\times10^7\ \mathrm{s^{-3}}$.

The physical-state equations are
\begin{align}
 \dot a_X&=-\gamma_a a_X+gb_Y,\\
 \dot a_Y&=-\gamma_a a_Y-gb_X+x,\\
 \dot b_X&=ga_Y-\gamma_r b_X-\Delta_b b_Y,\\
 \dot b_Y&=-ga_X+\Delta_b b_X-\gamma_r b_Y,\\
 \dot x&=v,\\
 \dot v&=-\omega_m^2x-\gamma_m v+2Ja_X+u+f_{\rm ext}.
\end{align}
The nominal model has $\Delta_b=0$, $\omega_m=2\pi\times0.6\ \mathrm{s^{-1}}$ and $\gamma_m=2\pi\times0.001\ \mathrm{s^{-1}}$. A nonzero effective SRC-mode detuning is introduced only in selected mismatch and frozen-stability tests.

Define a virtual displacement sensor
\begin{equation}
 s_v=K_{\rm out}(b_X+e_2),\qquad
 K_{\rm out}=\frac{g^2+\gamma_a\gamma_b}{g}.
\end{equation}
Its reference optical transfer function is
\begin{equation}
 H_0(s)=\frac{g^2+\gamma_a\gamma_b}{(s+\gamma_a)(s+\gamma_b)+g^2},
\end{equation}
which has unit DC gain. The controller is
\begin{equation}
 K(s)=K_0\frac{1+s/\omega_z}{1+s/\omega_d},\quad
 \omega_z=2\pi\times20,\quad\omega_d=2\pi\times2000.
\end{equation}
Choosing $K_0$ to give unity open-loop magnitude at 100 Hz yields $K_0=79377.052\ \mathrm{s^{-2}}$. The loop uses negative feedback and the mechanical susceptibility $(s^2+\gamma_ms+\omega_m^2)^{-1}$. Its nominal phase margin is $63.334^\circ$.

A one-state realization is
\begin{align}
 \dot w&=\omega_d(s_v-w),\\
 u&=-K_0\left[\frac{\omega_d}{\omega_z}s_v+
 \left(1-\frac{\omega_d}{\omega_z}\right)w\right].
\end{align}
Together with the six physical states and two matching states this gives nine states. The test acceleration is
\begin{equation}
 f_{\rm ext}(t)=10^{-9}[\sin(2\pi50t)+0.4\sin(2\pi130t)]\ \mathrm{m\,s^{-2}}.
\end{equation}
It is a small deterministic probe. The simulation does not interpret it as a measured seismic disturbance or inject a stochastic force spectrum into this control comparison.

Exact matrix-exponential propagation is used for each frozen 10-$\mu$s interval, with midpoint evaluation of the smooth setting and force. The comparison is repeated at 5 $\mu$s. Matching errors remain near numerical precision because the algebraic virtual-state identity is retained in each bin. Physical switching noise and unknown calibration are not tested by this identity check.

\section{Digital implementation and uncertainty tests}\label{sec:digital}
At sample interval $\Delta=1/f_s$, the digital example observes the current optical coordinate, computes the virtual sensor, updates the controller state and holds the new actuator command over the next interval. Let $x_p$ denote the six physical states and $A_p(r)$ the corresponding drift without instantaneous controller feedback. Then
\begin{equation}
 x_{p,k+1}=e^{A_p(r_k)\Delta}x_{p,k}
 +\int_0^\Delta e^{A_p(r_k)s}B_p\dd s\,[u_k+f_k].
\end{equation}
The matching state update treats the measured input as constant within a sample:
\begin{equation}
 e_{k+1}=e^{A_0\Delta}e_k+
 \int_0^\Delta e^{A_0s}L_{r_k}\dd s\;b_{X,k}.
\end{equation}
The controller low-pass state has the exact held-input update
\begin{equation}
 w_{k+1}=e^{-\omega_d\Delta}w_k+(1-e^{-\omega_d\Delta})s_{v,k}.
\end{equation}
These updates are causal. They approximate the intersample measured field by a hold, so they need not preserve the continuous identity exactly.

\begin{table}[ht]\centering
\caption{Digital displacement-trajectory error relative to an equally sampled reference.}
\begin{tabular}{rrr}\toprule
Sample rate (Hz)&Matched error (\%)&Unmatched error (\%)\\\midrule
16384&0.60522&6.94615\\
32768&0.28795&7.00923\\
65536&0.12590&7.05216\\
131072&0.04650&7.07702\\\bottomrule
\end{tabular}
\end{table}
The monotonic improvement of the matched result is a discretization diagnostic for this implementation. It does not establish the sample rate required by a complete detector. Anti-alias filtering, quantization, sensing delay and the installed digital control architecture would have to be modeled separately.

Frozen-setting scans vary $g$ by $\pm5\%$, linewidth and readout gain by $\pm10\%$, and effective detuning by $\pm1$ kHz. A first-order Pad\'e approximation represents delays up to 128 $\mu$s. Sixteen joint parameter corners are sampled at 101 settings each. Their worst real pole is $-154.805\ \mathrm{s^{-1}}$. This is a finite-grid stability check; a stable frozen family can still exhibit undesirable transients or switching behavior under uncertainty.

Additional finite driven-trajectory tests use the same perturbed plant in the reference and switched runs while retaining nominal matching coefficients. A $+5\%$ error in $g$ gives matched error 0.6945\%, compared with 6.4044\% without matching; a $-5\%$ error gives 0.8138\%, compared with 7.9140\%. Linewidth errors of $\pm10\%$ give about 0.750\% matched error. These are illustrative trajectories, not an uncertainty envelope.

A constant common sensing gain scales both the direct sensor and filter input, preserving matching relative to the equally scaled reference. A setting-dependent gain, lagged estimate or unequal branch scaling instead produces a residual. Joint perturbations can also partly cancel, so the individual trajectory tests do not bound the worst-case error.

\begin{figure}[tb]\centering\includegraphics[width=.94\textwidth,height=.69\textheight,keepaspectratio]{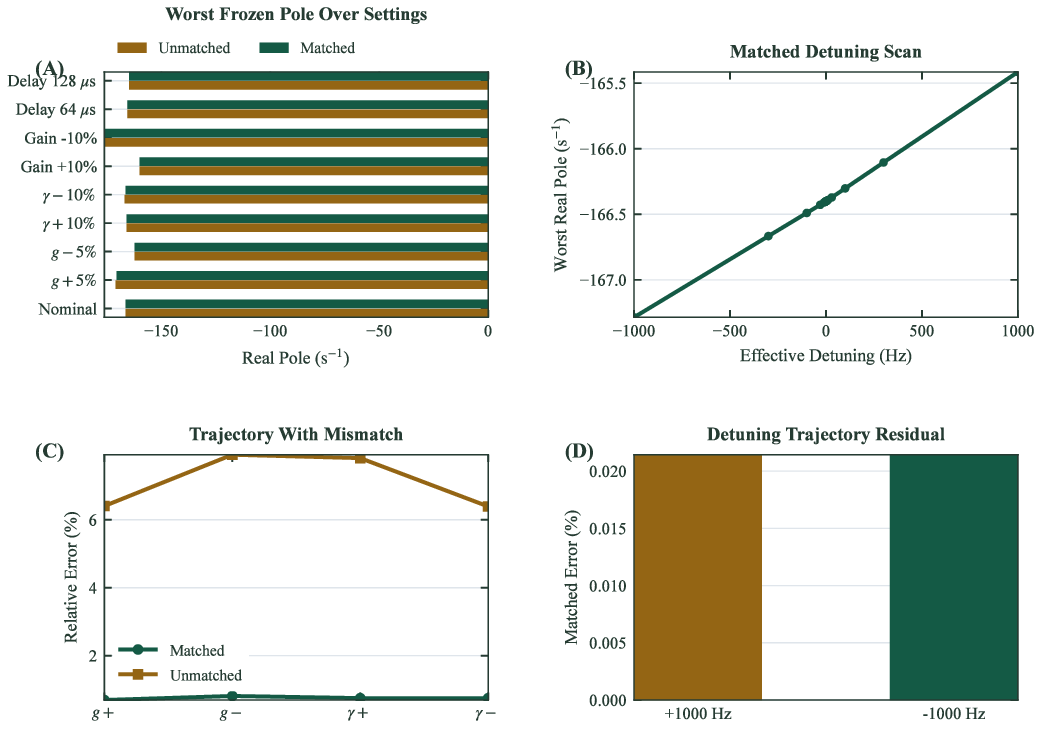}\caption{\textbf{Stability and mismatch diagnostics.} Maximum real pole in frozen-setting scans and finite driven-trajectory errors under optical-model perturbations. Negative frozen poles apply only to the sampled models. A common constant readout gain is a special benign perturbation in the matched comparison; it is not a model of setting-dependent calibration drift.}\label{fig:s2}\end{figure}

\section{Carrier displacement and optical resources}\label{sec:carrier}
For a normalized constant displacement drive, the reference coherent state is
\begin{equation}
 z_0=\begin{pmatrix}\gamma_a&g\\-g&\gamma_b\end{pmatrix}^{-1}\binom10,
\end{equation}
with second component $b_0$. Without a coherent correction, the new equilibrium replaces $\gamma_b$ by $\gamma_r$ and the output also acquires the gain $c_r$. The ratio of output carrier powers is obtained from $|c_rb_r/(c_0b_0)|^2$. At the active endpoint it is 0.1159887.

To hold $z_0$ fixed instead, inject a coherent field into the second optical equation. Its coupling is $\kappa_r=\sqrt{2\gamma_b}t_r/(1+r\ell)$. The equilibrium condition is
\begin{equation}
 A_rz_0+\binom10+\binom0{\kappa_rv_{\rm ff}}=0,
\end{equation}
which gives $v_{\rm ff}=(\gamma_r-\gamma_b)b_0/\kappa_r$. The outgoing coherent field includes both the cavity leakage and direct reflection of the injected field:
\begin{equation}
 o_{\rm ff}=c_rb_0-\frac{\ell+r}{1+r\ell}v_{\rm ff}.
\end{equation}
Omitting this direct term would give the wrong output power and resource accounting.

For $\epsilon=0$, algebra gives
\begin{equation}
 \frac{|v_{\rm ff}|^2}{|c_0b_0|^2}=\frac{r^2}{1-r^2},\qquad
 \frac{|o_{\rm ff}|^2}{|c_0b_0|^2}=\frac1{1-r^2}.
\end{equation}
Including 0.2\% module loss yields 1.68825 and 2.68825. Direct evaluation checks the equilibrium residual at 101 settings. Its near-zero value checks the coherent mean equations, not the noise of a real injection laser.

At a reference carrier scale $P_0=50$ mW, the required input displacement power is 84.4 mW. A weak injection tap with power coupling 0.002 requires an auxiliary beam of about 42.2 W to deliver that displacement. The same tap can inject additional vacuum and technical noise and must be included in the optical loss budget. The 50-mW scale is illustrative; it is not a measurement of the present detector carrier.

Balanced homodyne supplies a separate local oscillator and offers a direct bench test without an intentional differential-offset carrier \cite{fritschel}. Contrast-defect light, scattered light and local-oscillator fluctuations still require measurement. Their coupling to the output optics will determine whether this interface is suitable for detector integration.

\section{Passive closure and stationary quantum noise}\label{sec:quantum}
Write the original optical plant as $o=Mv+Hh+n$, where $v$ is its input field, $h$ is strain and $n$ collects independent internal-loss fields with covariance $C_n$. Introduce an external squeezed field $a$ and an independent loss vacuum $w$. A consistent closure can be written
\begin{align}
 b&=\ell Uo+\sqrt\epsilon\,w,\\
 v&=t_ra+rb,\\
 o_{\rm ext}&=t_rb-ra.
\end{align}
Here $U$ is the return-path quadrature rotation. Eliminating $v$ and $b$ gives the transfer matrices used in the main text:
\begin{align}
 R&=(I-\ell rMU)^{-1},& E&=\ell t_rUR,\\
 o_{\rm ext}&=B_va+EHh+En+B_ww,\\
 B_v&=t_rEM-rI,&B_w&=\sqrt\epsilon(rEM+t_rI).
\end{align}
Matrix order is retained. In particular, $MU$ and $UM$ need not commute. Equivalent input-side inverses follow from $(I-AB)^{-1}A=A(I-BA)^{-1}$.

For squeezed covariance $V$, independent internal loss and loop loss give
\begin{equation}
 V_o=B_vVB_v^\dagger+EC_nE^\dagger+B_wB_w^\dagger.
\end{equation}
With real homodyne vector $q=(\sin\zeta,\cos\zeta)^{\mathsf T}$ and detection efficiency $\eta=0.92$, the strain spectrum is
\begin{equation}\label{eq:Spsd}
 S_h(f)=\frac{\eta q^{\mathsf T}V_o q+1-\eta}{\eta|q^{\mathsf T}EH|^2}
 +S_{\rm cl}(f).
\end{equation}
The real part of the covariance contraction is taken numerically to remove roundoff-level imaginary remnants. The detector-vacuum term is not multiplied by the signal response. All signal and noise terms use the same quadrature convention.

GWINC supplies $M,H,C_n$ for the tuned signal-recycled model and the input filter propagation. We reconstruct the input covariance as a linear combination of $1$, $\cosh2r_s-1$, $\sinh2r_s\cos2\alpha$ and $\sinh2r_s\sin2\alpha$, where $r_s$ is the squeeze parameter and $\alpha$ its angle. This speeds repeated optimization while retaining the source filter, injection loss and the model's phase-noise prescription. The squeeze cap is 17.4 dB.

The generic classical floor is calculated by merging the historical optical parameters into the default aLIGO budget and subtracting its quantum term. It is then held fixed as a strain-referred contribution during optical closure. This treats classical noise as an equivalent input strain floor, which is a simplifying assumption. Real classical disturbances enter at several physical ports and can transform differently. A port-resolved measured budget would be needed for a detector prediction.

The stationary model uses $U=-I$ in the GWINC convention; the reduced time-domain system uses the corresponding phase convention for its canonical pair. Coherent spatial-mode mismatch and the full output geometry are omitted. Endpoint spectra, deterministic control drift and the finite optical-record test consequently describe different parts of the proposed system.

\section{Correlated records and information invariance}\label{sec:information}
A finite optical-record calculation verifies that signal and noise must be transformed together. For a continuous linear stochastic model with state $x$ and measured current,
\begin{equation}
 \dd x=Ax\dd t+B\dd W+bu\dd t,
 \qquad \dd y=Cx\dd t+D\dd W,
\end{equation}
the same Wiener increments enter the state and direct output. Ignoring this correlation changes the likelihood. Augment the state by the integrated output over one interval:
\begin{equation}
 F=\begin{pmatrix}A&0\\C&0\end{pmatrix},\qquad
 G=\binom BD.
\end{equation}
The exact noise covariance over a frozen interval is
\begin{equation}
 Q_\Delta=\int_0^\Delta e^{Fs}GG^{\mathsf T}e^{F^{\mathsf T}s}\dd s.
\end{equation}
A block exponential evaluates this integral without a time-step noise approximation. Its off-diagonal blocks give the state--output cross covariance required by a sequential innovations calculation.

For an entire record with mean derivatives $S$ and covariance $N$, a known nonsingular linear transform $T$ gives derivatives $TS$ and covariance $TNT^{\mathsf T}$. Then
\begin{align}
 J'&=(TS)^{\mathsf T}(TNT^{\mathsf T})^{-1}(TS)\\
 &=S^{\mathsf T}T^{\mathsf T}T^{-\mathsf T}N^{-1}T^{-1}TS
 =S^{\mathsf T}N^{-1}S.
\end{align}
This identity is a finite-record statement and does not rely on stationary spectra. It is consistent with the established ability to reproduce known linear feedback records by causal filtering \cite{harris}.

The numerical test uses 300 bins at 5 $\mu$s, a correlated optical noise model and a strictly causal kernel $K$. It sets $T=(I+K)^{-1}$, transforms both covariance and derivatives, and compares the Fisher matrices. The relative discrepancy is $7.53\times10^{-16}$, the minimum transformed covariance eigenvalue is 0.0969, and the transform condition number is 1.449. The kernel is an illustrative nonsingular record map; it is not a measured actuation response.

Optical tuning changes the outgoing state before measurement. By contrast, $T$ acts on a record already obtained, so a known invertible $T$ preserves its information. Clipping, discarded samples, added electronic noise and uncertain calibration violate that assumption. Retaining the raw readout and command records allows these effects to be assessed separately from servo processing.

The optical stochastic test omits the mechanical-control network; the nine-state deterministic test includes mechanical drift but no stochastic force realization. Stationary GWINC spectra include radiation pressure at the endpoints. A time-dependent likelihood combining these models is still needed. The present record-transformation check isolates numerical filtering from changes in optical information.

\section{Waveform derivatives and science observables}\label{sec:observables}
The inspiral proxy uses $I=\int_{20}^{1570}f^{-7/3}/S_h(f)\dd f$ and $A=(I/I_0)^{3/2}$. For fixed source parameters and detection threshold, the SNR scales as $\sqrt I$ and a Euclidean volume as $I^{3/2}$. We retain this scaling only as a normalized objective. A cosmological population, changing parameter distributions or pipeline thresholds would require a different calculation.

The high-frequency signal is a smooth-onset damped sinusoid,
\begin{equation}
 h(t)=A_h(1-e^{-t/t_r})e^{-t/\tau}\cos(\omega_0t-\phi)\Theta(t),
\end{equation}
with $\omega_0=2\pi\times3000\ \mathrm{s^{-1}}$, $\tau=0.01$ s and $t_r=0.0005$ s. At a fixed fiducial phase we use four local real templates: cosine and sine amplitude directions, and their products with $t/\tau$. The first two span amplitude and phase; the latter two span a decay-rate and frequency perturbation, up to a nonsingular coordinate rescaling.

For the Fourier convention $\tilde h(f)=\int h(t)e^{-2\pi ift}\dd t$, define $a=1/\tau$ and
\begin{equation}
 z_\mp(a)=a+2\pi i(f\mp f_0).
\end{equation}
The complex template vector before the onset subtraction is
\begin{equation}
 p(a)=\begin{pmatrix}
 \tfrac12(z_-^{-1}+z_+^{-1})\\
 (z_-^{-1}-z_+^{-1})/(2i)\\
 (z_-^{-2}+z_+^{-2})/(2\tau)\\
 (z_-^{-2}-z_+^{-2})/(2i\tau)
 \end{pmatrix}.
\end{equation}
The actual vector is $p(a)-p(a+t_r^{-1})$. At $\tau=0.01$ s, the last two entries contain the numerical factors 50 and $100/(2i)$. Overall common template scales cancel in generalized information ratios, but the nuisance directions must be projected consistently.

The four-parameter Fisher matrix is
\begin{equation}
 J_{ij}=4\int\frac{\operatorname{Re}[p_i^*(f)p_j(f)]}{S_h(f)}\dd f.
\end{equation}
Partitioning into amplitude/phase $n$ and shape $s$, the shape matrix is
\begin{equation}
 J_{\rm shape}=J_{ss}-J_{sn}J_{nn}^{-1}J_{ns}.
\end{equation}
The reported score $B=\lambda_{\min}(J_{\rm shape},J_0)$ is the largest scalar for which $J_{\rm shape}\succeq BJ_0$. It is invariant under a common invertible reparametrization of the shape coordinates. Its square root is a local precision comparison, not a waveform detection probability.

The reference $(I_0,J_0)$ is recomputed from the optimized ordinary readout. Idle and active endpoints keep its readout and squeeze settings fixed, avoiding an unmodeled angle switch during a signal. The information matrices assume stationary endpoint noise and a local waveform expansion. A real switch during a signal requires a nonstationary likelihood. The timing policy tries to finish the transition before the target onset, but its Gaussian coverage assumption is not a proof that every event meets that condition.

\begin{figure}[tb]\centering\includegraphics[width=.94\textwidth,height=.69\textheight,keepaspectratio]{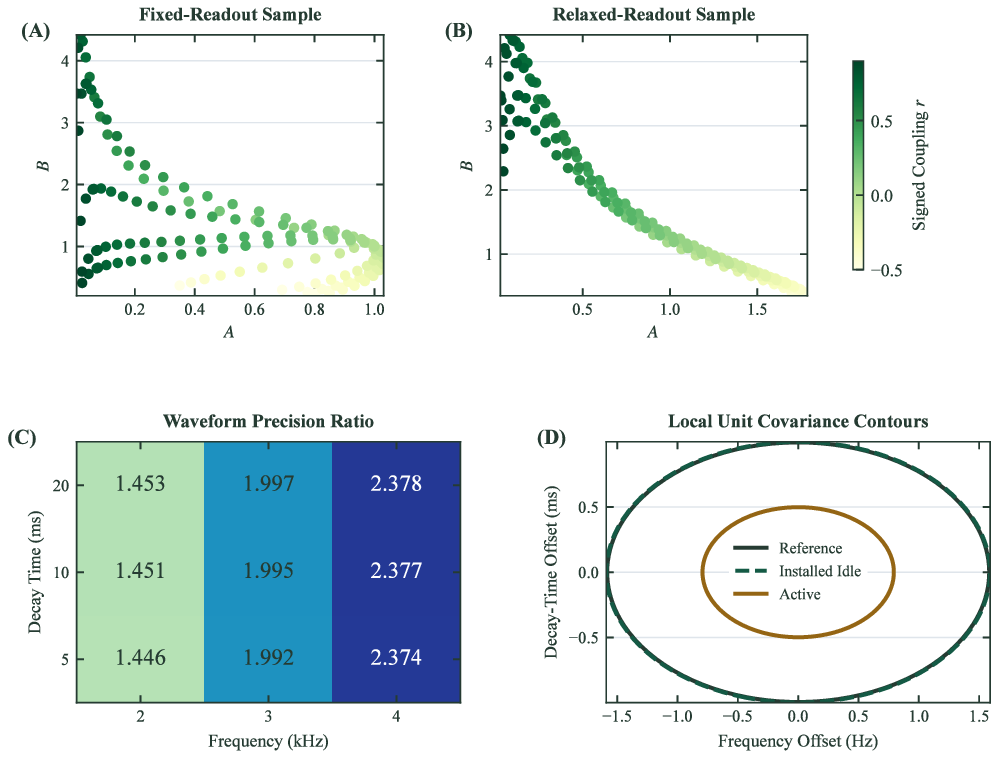}\caption{\textbf{Information and spectral comparisons.} Sampled static configurations under fixed and ideal frequency-dependent readout, a small waveform grid, and local unit-Mahalanobis covariance contours. The contours are not 68\% joint credible regions. The frequency-dependent comparator grants an independent real angle at every frequency without a realizability penalty, while retaining the sampled optical family and fixed input filter.}\label{fig:s3}\end{figure}

\section{Static optimization and the mixture envelope}\label{sec:baseline}
The ordinary reference optimizes $I_{\rm insp}$ over homodyne angle $\zeta\in[0.8,2.1]$, squeeze angle $\alpha\in[-0.8,0.8]$ and generated squeezing between 0 and 17.4 dB. Angles are in radians. The reported optimum is approximately $(1.553588,0.007005,12.406588)$ in these coordinates. No new-loop loss is charged to this reference.

The fixed-angle static family samples 29 evenly spaced signed couplings from $-0.5$ to 0.9 and adds $r_a=0.7924716604$, giving 30 settings. At each setting, weights $w=0,0.1,0.3,0.6,1$ optimize
\begin{equation}
 (1-w)\log A+w\log B.
\end{equation}
Two local Nelder--Mead starts are used, with bounded parameters and a maximum of 500 iterations. The better result is retained. The static configurations pay zero added module loss, while the installed idle and active configurations pay the assumed loss. This asymmetry is deliberately favorable to the static comparison.

For a stronger family, optimize a real readout vector independently at each frequency. The ratio of squared signal response to detected quantum noise is a generalized Rayleigh quotient:
\begin{equation}
 \mathcal R(q)=\frac{q^{\mathsf T}Qq}{q^{\mathsf T}Nq},\qquad
 Q=\eta\operatorname{Re}(HH^\dagger).
\end{equation}
Its maximum is $\lambda_{\max}(Q,N)$. For a two-dimensional matrix $X=N^{-1}Q$,
\begin{equation}
 \lambda_{\max}=\frac{\Tr X}{2}+
 \sqrt{\frac{(\Tr X)^2}{4}-\det X}.
\end{equation}
Roundoff-level negative discriminants are clipped to zero. An independent symmetric generalized eigensolver verifies the expression. The inverse eigenvalue plus the unchanged classical floor is the relaxed spectrum.

The relaxed family uses the same 30 couplings, weights $0,0.2,0.5,0.8,1$, and two starts for squeeze angle and strength. Frequency-dependent readout has no assigned loss or realization cost. This favors the comparator over the sampled fixed-readout family, although the input filter and optical search grid remain restricted.

For static scores $(A_k,B_k)$, time fractions $p_k$ satisfy $p_k\ge0$ and $\sum p_k=1$. At required inspiral score $A_*$, the linear program maximizes $\sum p_kB_k$ subject to $\sum p_kA_k\ge A_*$. The code passes the inequality to the solver as $-A^{\mathsf T}p\le-A_*$ and checks both normalization and the original inequality explicitly.

The envelope is piecewise linear in the achievable $(A,B)$ plane. This is the optimal mixture of the sampled scalar scores, not necessarily the minimum eigenvalue of a Fisher matrix pooled across settings. Averaging $B$ is the declared policy objective. If a shared physical parameter is to be inferred from different events, their complete Fisher matrices or full likelihoods should be combined and the optimization repeated for that task.

\section{Causal timing windows and inspiral cost}\label{sec:timing}
Use the restricted waveform $\tilde h=\mathcal A f^{-7/6}e^{i\Psi}$ with a 2PN phase,
\begin{align}
 \Psi={}&2\pi ft_c-\phi_c-\pi/4+\frac{3v^{-5}}{128\eta_m}
 (1+a_2v^2+a_3v^3+a_4v^4),\\
 v={}&(\pi GMf/c^3)^{1/3},\\
 a_2={}&3715/756+55\eta_m/9,\\
 a_3={}&-16\pi+4\beta,\\
 a_4={}&15293365/508032+27145\eta_m/504+3085\eta_m^2/72.
\end{align}
The mass parameters are $M=2.8M_\odot$ and $\eta_m=0.24$. Derivatives are taken in $t_c,\phi_c,\ln\mathcal M,\ln\eta_m$ and optionally the free spin-orbit coefficient $\beta$. The model follows the standard Fisher framework for inspiral parameter estimation \cite{cutler,poisson}, truncated deliberately for a transparent timing test.

The phase Fisher matrix through observed cutoff $f_c$ is
\begin{equation}
 \Gamma_{ij}=4\mathcal A^2\int_{20}^{f_c}
 \frac{f^{-7/3}\partial_i\Psi\partial_j\Psi}{S_i(f)}\dd f.
\end{equation}
The amplitude is chosen to give the stated full-band effective SNR under the installed-idle spectrum. It does not describe an independent network localization calculation. Complex-step differentiation evaluates the mass and spin derivatives. The time derivative is $2\pi f$ and the phase derivative is $-1$.

Let $d_t$ be the weighted time derivative and $Q_n$ an orthonormal basis for weighted nuisance derivatives. Then
\begin{equation}
 \sigma_t^{-2}=\|(I-Q_nQ_n^{\mathsf T})d_t\|^2.
\end{equation}
QR projection avoids an explicit inverse of an ill-conditioned Fisher matrix. The code retains the nuisance-basis condition number as a diagnostic. A small local variance does not establish calibrated coverage at low partial SNR, especially if higher-order spin, tides or waveform mismatch are important.

For SNR 32 and free $\beta$, the 56-Hz and 100-Hz cutoffs give $\sigma_t=0.1155904$ s and $0.01134446$ s. Assuming a Gaussian timing error, a $\pm3\sigma_t$ window covers $P_w=\operatorname{erf}(3/\sqrt2)=0.9973002$. Complete the ramp at forecast time minus $3\sigma_t$, and return after forecast time plus $3\sigma_t+0.12$ s. Including a 2-ms ramp gives
\begin{equation}
 T_{\rm active}=6\sigma_t+0.12+0.002.
\end{equation}
The timing calculation supplies an ideal latency allowance, not a measured pipeline delay or completeness.

At the late edge of the coverage window the switch began $6\sigma_t+0.002$ s before the actual merger. Charging the entire ramp as active gives a conservative split frequency from the leading inspiral relation
\begin{equation}
 t(f)=\frac5{256}(G\mathcal M/c^3)^{-5/3}(\pi f)^{-8/3}.
\end{equation}
Use $S_i$ below that frequency and $S_a$ above it in the inspiral integral. This gives the selected-event volume proxy $A_e$ and SNR fractions 0.93183 and 0.98897 relative to installed idle at 0.2\% loss. The selected-event penalty is much larger than the unrelated-source calendar-duty penalty and is retained in the final comparison.

\begin{figure}[tb]\centering\includegraphics[width=.94\textwidth,height=.69\textheight,keepaspectratio]{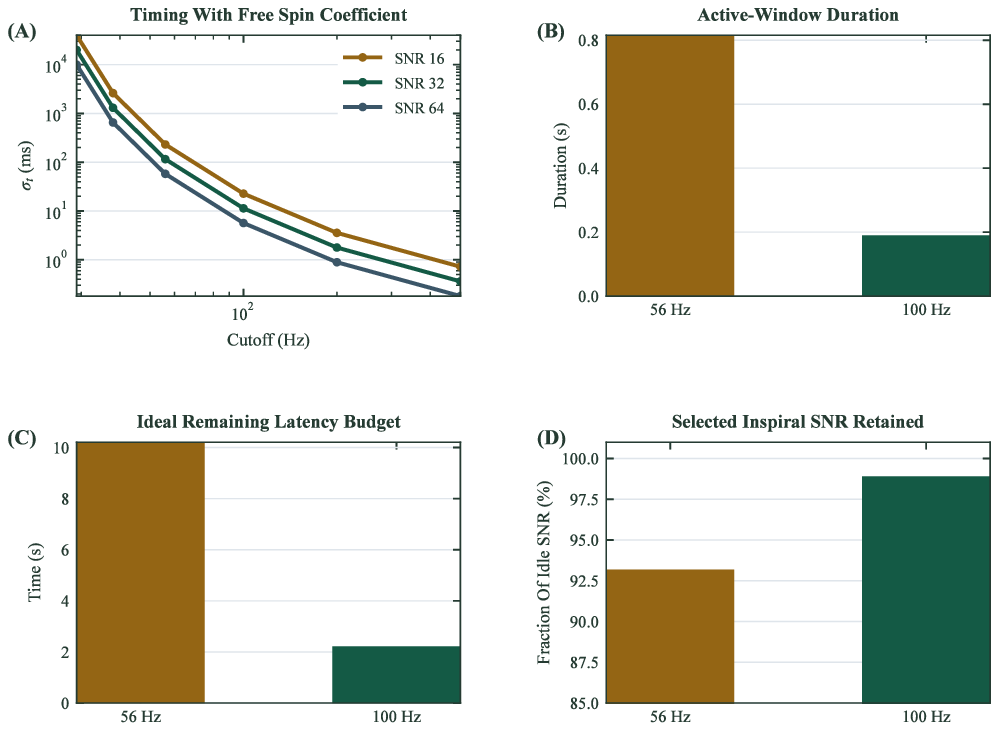}\caption{\textbf{Forecast and selected-event costs.} Timing uncertainty for three full-band SNRs, active-window duration and remaining ideal latency budget for the two selected cutoffs, and the inspiral SNR fraction retained by the selected event. All forecasts are local 2PN calculations with stated nuisance choices. These timing plots do not themselves determine detection-pipeline eligibility; the explicit population selection is evaluated in Sec.~\ref{sec:population}.}\label{fig:s4}\end{figure}

\section{Observing policy and comparison thresholds}\label{sec:policy}
Let $q$ be a uniform target-event eligibility fraction, independent of distance and waveform parameters in this toy model. Let $N_{\rm cand}=100$ per year, $N_{\rm false}=365.25$ per year, switching failure probability $p_f=10^{-3}$ and recovery time $T_{\rm rec}=600$ s. These are assumed values. With $Y=365.25\times86400$ s,
\begin{align}
 N_{\rm trig}&=qN_{\rm cand}+N_{\rm false},\\
 d_{\rm on}&=N_{\rm trig}T_{\rm active}/Y,\\
 d_{\rm lost}&=N_{\rm trig}p_fT_{\rm rec}/Y.
\end{align}
Small duty fractions are treated additively; overlapping windows and complex recovery histories are neglected.

Unrelated sources have proxy
\begin{equation}
 A_{\rm bg}=(1-d_{\rm on}-d_{\rm lost})A_i+d_{\rm on}A_a.
\end{equation}
For the selected target population, the event-correlated inspiral penalty gives
\begin{align}
 A_{\rm tar}&=(1-q)A_i+q(1-p_f)P_wA_e-d_{\rm lost}A_i,\\
 B_{\rm tar}&=(1-q)B_i+q(1-p_f)P_wB_a.
\end{align}
The convention gives no selected-event credit to failures or uncovered events and separately subtracts the average recovery cost from the inspiral proxy. This is a conservative score rule, not an exact stochastic model of an observing run. A population forecast should define how recovery affects all event classes and account for overlapping losses consistently.

The comparison is $B_{\rm tar}/B_{\rm stat}(A_{\rm tar})$, using the same inspiral proxy for the switched policy and the static mixture. A root of $B_{\rm tar}-B_{\rm stat}(A_{\rm tar})$ in $q\in[0,1]$ defines the reported eligibility threshold. The linear program is resolved at every root evaluation. No crossing is recorded when the switched score remains below the envelope throughout the interval.

\begin{table}[ht]\centering
\caption{Eligibility required to exceed the stronger sampled static envelope. A dash denotes no crossing for $q\le1$.}
\begin{tabular}{rrr}\toprule
Additional loss&56-Hz forecast&100-Hz forecast\\\midrule
0.2\%&0.5015&0.4367\\
0.5\%&0.5535&0.4782\\
1\%&0.6479&0.5523\\
2\%&0.8683&0.7199\\
5\%&---&---\\\bottomrule
\end{tabular}
\end{table}
At $q=0.8$ and 0.2\% loss, $B_{\rm tar}=3.37123$ in both timing cases because the covered active endpoint is the same. The inspiral proxies differ: 0.84046 at 56 Hz and 0.96584 at 100 Hz. The stronger static envelopes at those constraints are 2.62018 and 2.32137, giving ratios 1.28664 and 1.45226. These are increases in an average local information score. Taking their square roots would answer a different question and does not automatically give the precision improvement for one event or for a shared population parameter.

The eligibility threshold is a requirement on the trigger system, rather than a prediction of the timing Fisher calculation. Actual eligibility depends on source distance, mass, orientation, detector state and pipeline thresholds. Injection tests must estimate these dependencies and check the assumed Gaussian timing coverage at low partial SNR.

\begin{figure}[tb]\centering\includegraphics[width=.94\textwidth,height=.69\textheight,keepaspectratio]{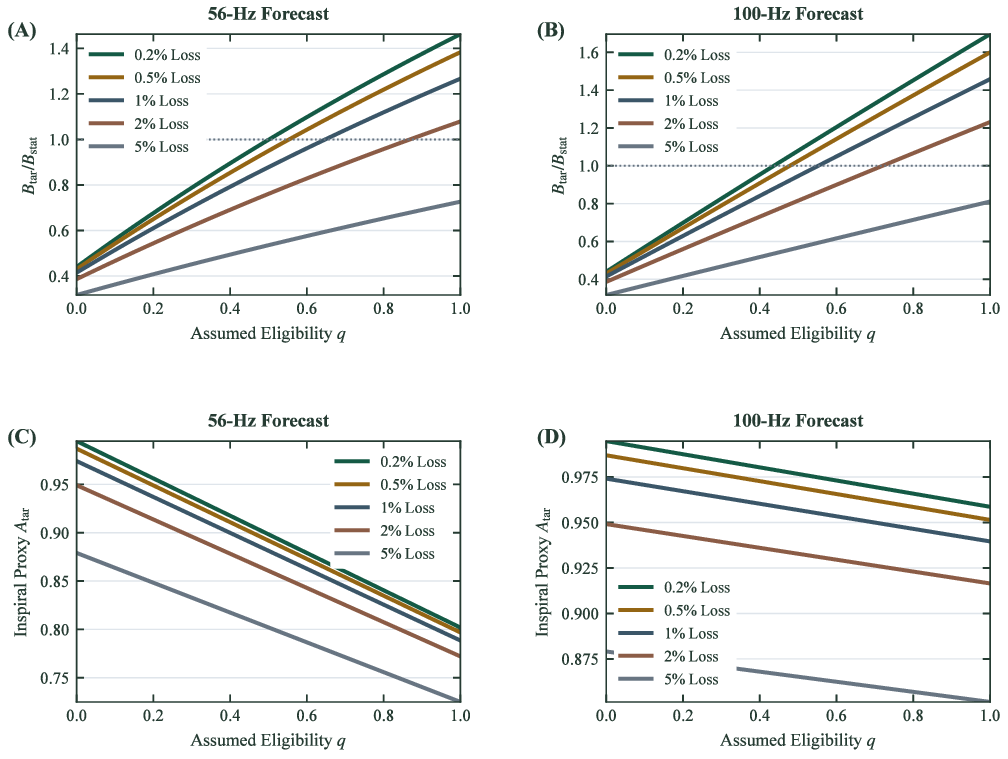}\caption{\textbf{Uniform-eligibility diagnostic.} Switching-to-static score ratios at five added-loss levels for the 56-Hz and 100-Hz scenarios, with the corresponding inspiral proxies. These curves weight events uniformly and use the earlier illustrative failure and false-trigger model. They are distinct from the information-weighted population yields in Sec.~\ref{sec:population} and the main text. Regions below unity fail this diagnostic comparison.}\label{fig:s5}\end{figure}

\section{Experimental interpretation and reproducibility}\label{sec:repro}
A prototype should first measure the setting-dependent optical transfer matrix and determine whether its drift variation is adequately represented by a change in $\gamma_r$. Independent injected displacement and actuator excitations can test the unchanged-input-coupling assumption. The matching filter should then be evaluated with real sampled data, including the latency and gain calibration actually available. Preserving a deterministic response and preserving a calibrated noise likelihood are separate requirements.

Carrier and local-oscillator measurements should accompany this test. The active endpoint strongly changes the DC-offset carrier, and coherent compensation has a substantial auxiliary-power cost. A balanced-homodyne bench interface avoids that particular mean-field resource but requires measured loss, phase noise and mode matching. Neither the matching proof nor a stationary spectrum establishes its integration with all detector control and alignment loops.

The population calculation in Sec.~\ref{sec:population} supplies the Letter's observing comparison. Earlier uniform-eligibility calculations illustrate a different selection model and are retained only for comparison. Main Fig.~1 shows the optical and digital connections. Main Fig.~2 combines the sampled control residual, event-information weighting, and loss, availability and latency scans. The code and data supporting this study will be provided by the corresponding author upon reasonable request.

The calculation includes 300 selected local optimizer solutions. Independent generalized eigensolutions agree with the relaxed-readout formula to relative error below $1.5\times10^{-15}$. Applying the results to LIGO requires measured controller, classical-noise and trigger inputs in place of the assumptions used here.

\subsection{Records needed for a reproducible prototype}
Every trial should retain the unfiltered homodyne record, the matched record, coupling commands, actuator commands, injected calibration waveform and an independent timing reference. Static calibration supplies $(A_r,c_r)$; a held-out ramp tests whether these quantities describe the transient. A loss monitor and an optical-power monitor distinguish a changed transfer function from an accidental change in probe strength. Receiver saturation and clipping are grounds to exclude a trial under a predeclared rule, not to smooth its residual.

For detector-level validation the nuisance model must be enlarged to include carrier leakage, sensing cross couplings and control-noise injection. The additive theorem remains a statement about the measured state model. If the fitted drift difference has a component outside the row space of $C$, an exact filter of the stated form does not exist; that residual must be modeled or a different measured coordinate must be added. Thus the factorization can be falsified directly from calibrated transfer measurements.

\section{Physical waveform errors and a small signal-family scan}\label{sec:physicalerrors}
The main shape score is invariant under a common invertible change of local coordinates, but physical errors require a specific coordinate map and waveform amplitude. Take the fiducial signal in the main article with $\phi=0$. The cosine and sine templates represent independent amplitude and phase directions. The two remaining templates are
\begin{equation}
 q_2(t)=\frac t\tau(1-e^{-t/t_r})e^{-t/\tau}\cos(2\pi f_0t)\Theta(t),
\end{equation}
\begin{equation}
 q_3(t)=\frac t\tau(1-e^{-t/t_r})e^{-t/\tau}\sin(2\pi f_0t)\Theta(t).
\end{equation}
With fixed rise time, $\partial_{\ln\tau}h=A_hq_2$ and $\partial_{f_0}h=-2\pi\tau A_hq_3$. Thus the coefficient coordinates satisfy $\theta_2=\delta\ln\tau$ and $\theta_3=-2\pi\tau\delta f_0$. The sign in the frequency coordinate changes the correlation sign but not either marginal standard deviation.

Let $F_k$ be the amplitude/phase-projected shape matrix in configuration $k$ before multiplication by amplitude. The covariance in template coordinates is $C_k=(A_h^2F_k)^{-1}$. In the physical coordinate order $(\delta\tau,\delta f_0)$, define
\begin{equation}
 D=\begin{pmatrix}\tau&0\\0&-1/(2\pi\tau)\end{pmatrix},\qquad
 C_k^{\rm phys}=DC_kD^{\mathsf T}.
\end{equation}
Then $\sigma_\tau=\tau\sqrt{C_{k,11}}$ and $\sigma_{f_0}=\sqrt{C_{k,22}}/(2\pi\tau)$. The information matrices are calculated from the full positive- and negative-frequency contributions in the real signal; the code does not replace the waveform by a positive-frequency pole alone.

The common strain amplitude is chosen using the reference cosine-template norm:
\begin{equation}
 A_h=\frac{20}{\sqrt{J_{00}^{\rm reference}}}.
\end{equation}
For the 3-kHz, 10-ms waveform this gives $A_h=3.37396\times10^{-21}$ in the adopted strain convention. The reference signal SNR is exactly 20 by construction. Applying the same amplitude to the installed-idle and active spectra gives SNRs 19.9058 and 39.9132. No source distance or merger energy is inferred from this normalization.

The local covariance ellipse $\Delta\theta^{\mathsf T}C^{-1}\Delta\theta=1$ is a unit-Mahalanobis contour, enclosing approximately 39.3\% probability for a two-dimensional Gaussian. A 68.3\% region requires the corresponding chi-square radius. At low SNR, a posterior need not be elliptical.

\begin{table}[ht]\centering
\caption{Minimum local precision ratio of the active endpoint to the ordinary reference across a declared waveform grid. Rise time is 0.5 ms; optical settings and additional loss are fixed.}\label{tab:wavegrid}
\begin{tabular}{rrrr}\toprule
$f_0$ (Hz)&$\tau=5$ ms&$\tau=10$ ms&$\tau=20$ ms\\\midrule
2000&1.4457&1.4507&1.4527\\
3000&1.9916&1.9953&1.9967\\
4000&2.3740&2.3765&2.3775\\\bottomrule
\end{tabular}
\end{table}
The small variation with decay time reflects the slowly varying endpoint spectrum over the narrow signal band in this example. The much larger frequency dependence reflects the optical response itself. The scan does not reoptimize the optical setting for each waveform. It therefore tests how a single chosen setting behaves across nearby signals, rather than selecting a favorable receiver separately for every injection.

The table and ellipse do not change the final observing policy, which remains defined at 3 kHz and 10 ms. A population objective should integrate an explicit waveform distribution and use a trigger-selection function that depends on source properties. The nine waveform cases retain the same normalization; their amplitudes, SNRs, marginal errors and correlations are evaluated separately from the population objective.

\section{Why continuous matching does not imply exact sampled matching}\label{sec:lifted}
The continuous identity uses the measured coordinate throughout each time interval. A digital implementation that retains only one held sample has a different information boundary. This can be seen even before adding a mechanical controller. At a fixed setting and with held input, the exact sampled plant is
\begin{equation}
 z_{k+1}=F_rz_k+G_ru_k,
 \quad F_r=e^{A_r\Delta},\quad
 G_r=\int_0^\Delta e^{A_rs}B\dd s.
\end{equation}
Suppose one tries the analogous additive sampled filter
\begin{equation}
 e_{k+1}=F_0e_k+L_{d,r}Cz_k.
\end{equation}
Adding states gives
\begin{equation}
 z_{v,k+1}=F_0z_{v,k}+G_ru_k+(F_r-F_0+L_{d,r}C)z_k.
\end{equation}
Exact agreement with the sampled reference for arbitrary states and inputs would require both $F_0-F_r=L_{d,r}C$ and $G_r=G_0$. Neither condition follows from the continuous factorization $A_0-A_r=L_rC$.

The matrix-exponential difference satisfies a Duhamel identity,
\begin{equation}
 F_0-F_r=\int_0^\Delta e^{A_0(\Delta-s)}(A_0-A_r)e^{A_rs}\dd s
 =\int_0^\Delta e^{A_0(\Delta-s)}L_rCe^{A_rs}\dd s.
\end{equation}
Although the generator difference is rank one, the measured row $Ce^{A_rs}$ changes during the interval. Its integral need not factor through the single row $C$. Physically, the outgoing coordinate contains information about the other optical coordinate after it evolves, and the held initial sample does not retain all of that intersample information.

For $C=(0\ \ 1)$, the factorization requires the first column of $F_0-F_r$ to vanish. At the active endpoint it does not. A direct matrix-exponential calculation gives
\begin{table}[ht]\centering
\caption{Failure of the single-held-sample drift factorization at the active endpoint. The singular-value ratio is diagnostic, not a servo error.}
\begin{tabular}{rrr}\toprule
$f_s$ (Hz)&$\|(F_0-F_r)(1,0)^{\mathsf T}\|_2$&$s_2/s_1$\\\midrule
16384&0.65361&0.31832\\
32768&0.45948&0.51143\\
65536&0.30510&0.22680\\
131072&0.16357&0.03619\\\bottomrule
\end{tabular}
\end{table}
These values concern optical states with their stated normalization. They are not percentages of displacement error. The full control trajectory can remain close to its reference because the measured force, waveform bandwidth and closed-loop dynamics occupy a restricted part of the state space. This is why the table does not contradict the much smaller sampled displacement errors in the main text.

At sufficiently small $\Delta$, $F_0-F_r=(A_0-A_r)\Delta+O(\Delta^2)$, so the unmeasured-column residual vanishes at higher order than the leading generator difference. The relevant optical linewidths are large, however, and this asymptotic limit should not be assumed at an arbitrary audio sample rate. The actual sampled servo must be propagated and checked as done in Sec.~S5.

Known actuator inputs could be included in an augmented digital compensation term to address $G_0-G_r$. Unknown gravitational-wave input cannot simply be supplied to that term. Additional measurements, integrated-output samples, state observers or a different lifted realization may improve the digital implementation. The failure demonstrated here applies only to the same additive architecture driven by one instantaneous held coordinate; it is not an impossibility theorem for digital control.

The continuous identity and the sampled test answer different implementation questions. The former verifies the state construction; the latter measures the error at the chosen audio sample rate. Matrix-exponential singular values and column norms test the sampled factorization directly.

\section{Population weighting, reliability and experimentally measured requirements}\label{sec:uniform_population}
The uniform eligibility variable $q$ is deliberately a reduced description. In a realistic survey, eligibility depends on source parameters $\lambda$ and detector state. Let $p(\lambda)$ be the population weight and $q(\lambda)$ the probability of an actionable early trigger. A more complete score would take the form
\begin{equation}
 \bar B=\int p(\lambda)\{[1-q(\lambda)]B_i(\lambda)
 +q(\lambda)P_{\rm success}(\lambda)B_a(\lambda)\}\dd\lambda,
\end{equation}
with an analogous expression for inspiral cost. The success probability includes timing coverage, latency, actuator completion and retention of usable data. It need not factor into independent constants.

The toy model replaces these functions by a uniform $q$, a fixed waveform score and $(1-p_f)P_w$. That makes the required eligibility explicit, but it cannot determine how many sources meet it. Nearby loud binaries may have better timing and larger postmerger amplitudes than the rest of the population; treating eligibility as independent of distance can therefore distort either the benefit or the cost. An injection campaign should estimate the joint distribution, rather than substitute a marginal early-warning fraction into the toy equation.

False triggers primarily charge active time and recovery risk in the present model. In practice they can also bias operator decisions, interact with data-quality vetoes or change the state in which a true event arrives. A switching policy may require minimum dwell times, a veto during unstable operation and a rule for overlapping triggers. These rules should be included in a chronological simulation of observing time. They are not captured by adding two small duty fractions, even if that approximation is adequate for the illustrative low-rate numbers used here.

In the earlier uniform-eligibility diagnostic, 0.2\% added loss gives a required eligibility of approximately 0.44--0.50 under the assumed timing and recovery costs. At about 5\% loss, that diagnostic has no favorable crossing. These thresholds concern the uniform model; Sec.~\ref{sec:population} supplies the Letter's source-dependent comparison. Loss and carrier-power measurements can therefore guide whether to proceed with trigger integration.

The static comparator also needs an experimental definition. A detector may have a finite set of commissioned configurations with different input filters, output readout or thermal states. The sampled theoretical family here grants ideal frequency-dependent readout but holds other settings fixed. An experimentally available family could be stronger in some respects and weaker in others. The appropriate comparison is the best feasible observing schedule under the same power, downtime and science constraints, with a separate oracle relaxation used to identify remaining headroom.

Detector-level testing requires measured sensing and actuator matrices, calibration drift, insertion loss, carrier and local-oscillator noise, transition duration, failure and recovery distributions, and trigger timing conditional on source strength. Optical bench tests can establish the transfer and control models. Hardware injections and realistic alert injections can then test the waveform likelihood and observing policy.

These tests can reject the design if the measured drift fails the factorization, sampled errors exceed the control tolerance, carrier handling exceeds the loss budget, or source selection supplies too little information. Passing them would support a detector integration study.

\section{Verification record and model boundaries}\label{sec:audit}
The numerical calculation is organized around several models with different domains of validity. Table~\ref{tab:layers} identifies what each layer contains and the observable it supports. A result in one row does not automatically validate the omitted dynamics in another. This distinction is particularly important when a deterministic algebraic identity is combined with a stationary quantum-noise calculation and a population score.
\begin{table}[ht]\centering\small
\caption{Model layers and supported observables.}\label{tab:layers}
\begin{tabular}{p{.22\textwidth}p{.38\textwidth}p{.32\textwidth}}\toprule
Layer&Included dynamics&Supported result\\\midrule
Tuned optical identity&Two signal coordinates, known $r(t)$, unchanged input coupling&Exact reference virtual state under the factorization\\
Mechanical drift&Four optical coordinates, one mechanical mode, controller and filter&Deterministic displacement-trajectory comparison\\
Sampled servo&Held actuator and measured input, exact interval plant propagation&Implementation-specific finite-rate residual\\
Correlated optical record&Process and output noise with their cross covariance&Information invariance under a known invertible record map\\
Stationary GWINC endpoints&Finite propagation, radiation pressure, squeezing, loss vacuum, generic classical floor&Endpoint spectra and local waveform Fisher matrices\\
Timing and policy&Truncated 2PN Fisher forecast, Gaussian coverage, assumed eligibility and recovery&Conditional comparison with sampled static mixtures\\\bottomrule
\end{tabular}
\end{table}

The original numerical calculation was rerun for the manuscript. The fixed-angle and relaxed static families each retain 150 successful local optimization results. Successful termination verifies that the chosen local solver met its stopping conditions; it is not a certificate that the optical grid or local search contains the global optimum. The linear-program mixture constraints are checked in the original sign convention after solving.
\begin{table}[ht]\centering\small
\caption{Selected numerical consistency checks and their scope.}\label{tab:verification}
\begin{tabular}{p{.44\textwidth}p{.22\textwidth}p{.26\textwidth}}\toprule
Check&Result&Interpretation\\\midrule
Continuous matched trajectory error&$1.98\times10^{-13}$&Algebraic identity in the nominal model\\
Halved-step matched error&$2.13\times10^{-13}$&No discretization-driven mismatch of that identity\\
Finite-record Fisher invariance&$7.53\times10^{-16}$ relative&Signal and covariance transformed consistently\\
Independent relaxed-readout eigensolver&$1.45\times10^{-15}$ relative&Two-dimensional Rayleigh-quotient implementation\\
Maximum relaxed/fixed PSD ratio&0.999999986&Relaxation does not worsen tested fixed readout\\
Joint frozen-corner worst real pole&$-154.805\ \mathrm{s^{-1}}$&Stable tested frozen matrices\\
Selected static local solutions&150 + 150 successful&Local convergence, not global optimality\\\bottomrule
\end{tabular}
\end{table}

The added waveform-observable calculation is checked against the main endpoint score. At 3 kHz and 10 ms, its smallest generalized precision ratio is 1.9952698, matching the original score. Its covariance transformation gives frequency and decay-time errors from the same matrix; those errors are not obtained by fitting a visually favorable noise curve. The same waveform amplitude is retained across configurations within each row, and reference SNR is reset only when a different waveform is selected for the small grid.

The sampled-factorization calculation evaluates optical matrix exponentials directly. Its nonzero unmeasured columns explain why the continuous generator identity need not survive one-sample lifting. The resulting servo error is evaluated separately by propagating the nine-state and held-input systems under the specified force.

The timed policy output defines the earlier uniform-eligibility diagnostic, including selected-event inspiral loss and timing coverage. The population calculation in Sec.~\ref{sec:population} supplies the Letter's final observing comparison. Intermediate scenarios that charge only time duty are excluded from that comparison. Endpoints, static families, timing, observing policies, waveform and digital diagnostics were evaluated in sequence, with source-file hashes checked before and after the calculation.

The tests omit measured multivariable controls, spatial-mode propagation, stochastic carrier switching and empirical alert and failure distributions. Replacing these assumptions with collaboration data is the next step toward a detector prediction.

\section{Minimal witness space and excess sensor noise}\label{sec:witnesssupp}
Let the added observation have matrix $W$. Full-state additive matching requires a matrix $\widetilde L$ with $D=\widetilde L[C^{\mathsf T},W^{\mathsf T}]^{\mathsf T}$. Therefore $\operatorname{row}(D)$ must be contained in the augmented observation row space. Projection onto $\ker C$ gives the lower bound $\operatorname{rows}(W)\geq\operatorname{rank}(DQ)$. Choosing the rows of $W$ as a basis of $\operatorname{row}(DQ)$ attains it. For a time-varying family the same rows must span every such residual row space; merely counting the rank at one setting is insufficient.

For the four-quadrature optical family, $C_2$ selects the last two coordinates and $D=DC_2^{\mathsf T}C_2$. The virtual state $z_v=z+e$, with $\dot e=A_0e+DC_2^{\mathsf T}y$, consequently follows $\dot z_v=A_0z_v+Bu$ for noiseless calibrated $y=C_2z$ and matched initial conditions. With sensor noise $n$, the extra state drive is $DC_2^{\mathsf T}n$. At a frozen setting the virtual-output noise transfer is
\begin{equation}
 K(s)=I+C_2(sI-A_0)^{-1}DC_2^{\mathsf T},\qquad
 S_{y_v}^{\rm extra}=K R_\zeta K^\dagger.
\end{equation}
The main-text witness figure reports this spectrum divided by the unsplit state-referred vacuum level $|c_r|^{-2}$, for equal known scalar readout gains. This is the \emph{excess} noise from the splitting vacuum; the physical input field already contains its own quantum and classical fluctuations. Detector inefficiency and correlated electronic noise must be added separately. The calculation therefore neither double-counts the original field vacuum nor assumes a noiseless witness.

The detuned witness calculation uses the same $g$, $\gamma_a$, $\gamma_b$ and return loss as the main optical model. Its dimensionless optical drive is $\sin(2\pi600t)+0.4\sin(2\pi1400t)$ on the $p_a$ equation. The setting follows a cubic smoothstep from zero to its active value over $2$ ms. Each bin is propagated by a matrix exponential with the midpoint setting and input; the virtual/reference identity is exact for that common discretized drive. No measurement noise is drawn in the trajectory test. The separate frequency-domain calculation supplies the vacuum penalty, without claiming noisy closed-loop trajectory matching. The numerical checks include the trajectories, spectra, ranks and halved-step propagation.

\section{Signal-dependent selection and net observing benefit}\label{sec:population}
This section supplies the population calculation used in the Letter. Sections S10--S12 and S16 retain the earlier, uniformly eligible diagnostic score for comparison. That score averages a local two-parameter metric; it is not the accumulated information evaluated here. The static comparator is reoptimized for the same population objective.

\subsection{An additive scientific objective}
Let event $n$ have waveform $h_n(f;\kappa,\nu_n)$, where $\kappa$ is a shared fractional shift of a standardized remnant frequency and $\nu_n$ contains that event's amplitude, phase and decay time. The joint Fisher matrix has no cross-event nuisance blocks. Eliminating all $\nu_n$ therefore gives
\begin{equation}
 {\cal I}_{\kappa}=\sum_n\left[J_{\kappa\kappa,n}-J_{\kappa\nu,n}J_{\nu\nu,n}^{-1}J_{\nu\kappa,n}\right].
\end{equation}
The implementation first eliminates amplitude and phase to obtain the $2\times2$ frequency--decay matrix $F$. It then eliminates decay time, $K=F_{ff}-F_{f\tau}^2/F_{\tau\tau}$. The constant Jacobian between the frequency coordinate and $\kappa$ cancels in $j=K/K_0$. Direct elimination from the full four-parameter matrix agrees with this sequential calculation to relative error $1.2\times10^{-16}$. At the nominal installed loss, $j_i=0.99060258$ and $j_a=3.98417281$.

The signal family has a 3-kHz oscillation, 10-ms exponential decay and 0.5-ms rise. Remnant amplitude scales with the same effective distance as the inspiral. All sources have the same normalized waveform shape. Thus this is a standardized-population experiment, not a mass distribution, an equation-of-state forecast or a reconstruction of numerical-relativity waveforms. Independence of event nuisances is essential for the additive information formula. A common waveform-calibration nuisance would require a joint projection after summation.

\subsection{Distance selection and timing}
Define $x=D_{\rm eff}/D_0$, with reference full-inspiral SNR $8/x$. For relative inspiral distance $d$, a Euclidean source distribution gives event measure $3N_0x^2\dd x$ on $0<x<d$. Information per event is proportional to $j/x^2$, so
\begin{equation}
 A=d^3,\qquad Y=\int_0^d j\dd x=jd.
\end{equation}
The normalization of $Y$ includes the reference factor $3N_0K_0$. A cut $a<d$ retains event fraction $(a/d)^3$ but information fraction $a/d$. The mean is finite as $x\to0$, but the untruncated model has no finite second moment of single-event information: its integrand scales as $x^2(x^{-2})^2=x^{-2}$. This follows from extending the Euclidean density to arbitrarily small distance. A finite catalogue has finite information almost surely, but exceptionally nearby sources produce a heavy upper tail. Ratios of the expected accumulated information, and their square roots, therefore do not specify the mean or median precision gain of a finite campaign. A forecast of that distribution would require explicit catalogue sampling and a justified nearby-source population; it is not supplied by the renewal check, which tests observing time only.

The inspiral has total mass $2.8M_\odot$ and symmetric mass ratio $0.24$. A local 2PN phase calculation projects out phase, masses and a free spin-orbit coefficient using a weighted QR decomposition. At a fixed early cutoff, its timing standard deviation is $s_tx$. The partial-SNR threshold is applied to the installed idle spectrum. For early threshold $\rho_E$,
\begin{equation}
 a=\frac{8}{\rho_E}\sqrt{I_i(f_c)/I_0},\quad
 p(x)=\eta\,\mathbf 1_{x<a}\,F_\Lambda\!\left(t_c-3s_tx-t_r\right).
\end{equation}
Here $I_i(f_c)=\int_{20}^{f_c}f^{-7/3}/S_i(f)\,\dd f$, $I_0$ is the reference full-inspiral integral, $t_c$ is the remaining inspiral time at the cutoff, and $t_r=0.002$ s. The latency CDF is zero for a nonpositive argument. Otherwise $F_\Lambda(u)=\Phi[\ln(u/m_\Lambda)/\sigma_\Lambda]$, with nominal $m_\Lambda=1$ s and $\sigma_\Lambda=0.5$. The nominal additional availability is $\eta=1$. Latency is independent of distance except through its causal deadline. The threshold is a sharp expected-SNR selection; trigger-statistic fluctuations and their correlation with parameter estimation are not modeled.

The active interval is $T(x)=6s_tx+0.122$ s. Gaussian timing coverage is $P_w=\operatorname{erf}(3/\sqrt2)=0.9973002$. The earliest possible switching epoch is evaluated at lead $6s_tx+t_r$. Before that epoch the selected inspiral uses the idle spectrum; after it, the active spectrum. Let $D(x)$ indicate that this conservative split-spectrum SNR is at least eight. In both reported cases $D(x)=1$ for every selected distance. This directly checks catalogue retention instead of multiplying every selected event by a reduced horizon-volume proxy.

\subsection{Renewal cost and yield equations}
The detector alternates between search intervals and busy intervals. Real and false triggers can start a busy interval only during search. Busy intervals do not generate further accepted triggers. Their mean duration includes the active interval and, with probability $p_f$, an additional recovery time $T_R$. With rates expressed in inverse seconds,
\begin{align}
 R_T&=N_0\int_0^a3x^2p(x)\,\dd x+R_F,\\
 L^{-1}&=1+N_0\int_0^a3x^2p(x)T(x)\,\dd x+R_FT(a)+R_Tp_fT_R.
\end{align}
False triggers are assigned the longest active duration, $T(a)$. Real trigger distances follow density proportional to $3x^2p(x)$. A failed or timing-uncovered selected source receives no detection or information credit. With $s=(1-p_f)P_w$ the general yields are
\begin{align}
 A&=L\left[d_i^3-\int_0^a3x^2p(x)\,\dd x+s\int_0^a3x^2p(x)D(x)\,\dd x\right],\\
 Y&=L\left[j_id_i-j_i\int_0^ap(x)\,\dd x+sj_a\int_0^ap(x)D(x)\,\dd x\right].
\end{align}
The Letter's expressions follow when $D=1$. These integrals assume $a\le d_i$, as holds in the computed cases. Selected-source credit is attached to the trigger that started its busy interval; the live factor excludes unrelated arrivals during that interval. This avoids charging the selected source twice for the same dead time.

The nominal rates are $N_0=100$ per search year and $R_F=1$ per day, using 365.25 days per year. We set $p_f=0.001$ and $T_R=600$ s. These are operational scenarios rather than measured pipeline statistics. A random recovery-time distribution can replace $T_R$ by its conditional mean in this renewal model, provided the relevant renewal independence assumptions remain valid.

\subsection{Static comparison and numerical results}
Each static endpoint has $A_k=d_k^3$ and $Y_k=j_kd_k$. Its optimal source-independent time allocation maximizes $\sum_kp_kY_k$ subject to $\sum_kp_kA_k\ge A$ and $\sum_kp_k=1$. The added hardware loss is waived for the comparator and its real homodyne angle is independently optimized at each frequency. The optical family and input source filter remain fixed. Thirty signed return amplitudes span $[-0.5,0.9]$. At each amplitude we optimize the weighted logarithmic objectives with weights $0,0.25,0.5,0.75,1$, using two starts for source angle and squeezing strength. The resulting 150 endpoints are combined with 150 retained endpoints from the previous objective. All new local optimizations report convergence. This is a finite sampled-family envelope, not a global bound over optical architectures.

\begin{table}[ht]\centering\small
\caption{Population results for $\epsilon=0.002$, $\rho_E=12$, median latency 1 s and the nominal reliability scenario. Yields are normalized to the same reference population.}
\begin{tabular}{lrr}\toprule
Quantity & $f_c=56$ Hz & $f_c=100$ Hz\\\midrule
Early distance $a$ &0.42761&0.55191\\
Accepted event fraction &0.07860&0.15914\\
Accepted information fraction &0.42836&0.52168\\
Boundary timing error (s)&0.19807&0.02509\\
Boundary active duration (s)&1.31040&0.27254\\
Renewal live fraction &0.99997749&0.99998948\\
Detection yield $A$ &0.99443&0.99415\\
Information yield $Y$ &2.26260&2.54012\\
Static yield at the same $A$ &1.41961&1.41993\\
Information ratio &1.59382&1.78891\\
Square-root information ratio &1.26247&1.33750\\\bottomrule
\end{tabular}
\end{table}
The static optimum near these yields mixes approximately 50.6\% of its search time at $r=-0.3$ with 49.4\% at $r=0.6$. Their respective $(A,Y)$ pairs are approximately $(1.65604,0.66818)$ and $(0.31531,2.19093)$. The exact allocations for every scenario are saved with the results. Both static allocations are granted their optimized source settings. Switching keeps its source setting fixed across the selected event.

The scan includes five losses from 0.2\% to 5\%, thresholds 8, 10, 12 and 16, both early cutoffs, and 51 additional-availability values. A separate 100-Hz stress scan varies median latency over 0.1, 1, 2, 5 and 10 s, false triggers over 1 and 100 per day, and failure probability over 0.001, 0.01 and 0.05. At 2\% loss the nominal 56- and 100-Hz ratios are about 1.21 and 1.34; both fall below one at 5\%. The crossings identify when the modeled observing costs exceed the information benefit.

\subsection{Independent verification and application limits}
Gauss--Legendre integration with 256 nodes is checked against adaptive quadrature. The displayed yields agree to numerical precision. A two-million-cycle renewal simulation samples exponential search times, real versus false triggers, the conditional real-source distance distribution, Bernoulli switch failures and recovery intervals. For the nominal 100-Hz case it gives $L=0.99998945$, compared with $0.99998948$ analytically; its estimated standard error is $1.6\times10^{-7}$. The separate full-matrix nuisance projection supplies an independent check on the science objective.

The gain is an expected value for the specified population and operating model. Its application depends on source masses and orientations, remnant survival, waveform errors, measured alerts and latency, calibration and feasible static alternatives. Nearby sources dominate the chosen information objective. A different physical parameter or a common waveform error can change this weighting and should be included before interpreting the gain as an observing forecast.

\section{Finite-Campaign Information And Nearby Sources}\label{sec:campaign}
The mean-information comparison integrates over a continuous standardized source population. It does not imply that the reciprocal of the mean information equals the mean parameter variance. Let a detected event at effective distance $x$ contribute $K/x^2$ to a shared parameter, with events forming a Poisson process of intensity $3\Lambda x^2\,\dd x$ over $0<x<d$. The expected accumulated information is
\begin{equation}
 \mathbb E\mathcal I=3\Lambda Kd.
\end{equation}
Its variance, however, is $3\Lambda K^2\int_0^d x^{-2}\,\dd x$, which diverges in this ideal continuum. An arbitrarily close, very rare source gives the large-information tail. This does not invalidate the finite first moment used in the observing objective.

For a declared lower distance $x_{\min}>0$, the same Poisson model gives
\begin{align}
 \mathbb E\mathcal I&=3\Lambda K(d-x_{\min}),\\
 \operatorname{Var}\mathcal I&=3\Lambda K^2\left(x_{\min}^{-1}-d^{-1}\right).
\end{align}
A sharp selection at $x=a$, with $x_{\min}<a<d$, then contains the event fraction $(a^3-x_{\min}^3)/(d^3-x_{\min}^3)$ and information fraction $(a-x_{\min})/(d-x_{\min})$. The $q^{1/3}$ law follows as $x_{\min}\to0$. A real nearby-source population, mass distribution, remnant survival probability and calibration covariance should replace this standardized continuum when forecasting campaign quantiles. The two-million-cycle renewal check in this supplement tests the live-time calculation, not this astrophysical population distribution.